\documentclass[12pt,draftcls,journal,onecolumn]{IEEEtran}
\usepackage{amsfonts,color,morefloats,pslatex,graphicx,graphics}
\usepackage{amssymb,amsthm, amsmath,latexsym}

\newtheorem{theorem}{Theorem}
\newtheorem{lemma}[theorem]{Lemma}
\newtheorem{remark}[theorem]{Remark}
\newtheorem{proposition}[theorem]{Proposition}

\newtheorem{example}[theorem]{Example}

\newcommand{\Tr}{{\mathrm{Tr}}}

\newcommand{\Supp}{\operatorname{Supp}}

\newcommand{\wt}{{\mathtt{wt}}}

\newcommand{\RM}{{\mathrm{RM}}}

\newcommand{\F}{{\mathbb{F}}}

\usepackage{blindtext}

\ifCLASSINFOpdf

\else

\fi

\begin{document}
%
\title{Generalized Hamming Weights of Several Families of Punctured Binary Linear Codes
}
\author{Wenwen Chen, Wei Lu$^{*}$, Xiaoqiang Wang, Dabin Zheng}

\renewcommand{\thefootnote}{\empty}
\footnotetext{\thanks{Corresponding author*. }
\newline \indent Wenwen Chen, Wei Lu, Xiaoqiang Wang and Dabin Zheng are with the Hubei Key Laboratory of Applied Mathematics, Faculty of Mathematics and Statistics, Hubei University, Wuhan 430062, China (E-mail: chewewe@163.com; weilu23@hubu.edu.cn; waxiqq@163.com;  dzheng@hubu.edu.cn).}

\maketitle

\begin{abstract}
Generalized Hamming weights are important parameters of linear codes
and have applications in information theory and cryptography.
The parameters and weight distributions of several families of
punctured binary linear codes with trace-one sets or cyclotomic
classes as position sets have been determined in the literature.
However, their generalized Hamming weights were not investigated
in the original study.
In this paper, we establish a sufficient criterion for determining
the complete weight hierarchy of a binary linear code by combining
the support properties of subcodes with the affine geometry of
generator matrix columns.
Applying this criterion, we determine the complete weight hierarchy
of a general family of binary defining-set codes.
By establishing permutation equivalences between two families of
punctured binary linear codes and particular members of this family,
we obtain their complete weight hierarchies.
Combining quadratic form techniques with the proposed criterion,
we further determine the complete weight hierarchies of punctured
codes arising from relative trace functions and quadratic extensions
of first-order Reed--Muller codes.
Finally, for punctured codes with cyclotomic classes as position sets,
we determine the complete weight hierarchy in the nontrivial case
where the underlying function is constant on the position set,
and the first two generalized Hamming weights when the function
takes three distinct values.
\end{abstract}



%

\section{Introduction}
\label{sec:introduction}

Let $\mathbb F_2$ denote the binary field. A binary $[n,k,d]$ linear
code $C$ is a $k$-dimensional subspace of $\mathbb F_2^n$ with minimum
Hamming distance $d$.
The dual code of $C$ is defined by
\[
C^\perp=\{\mathbf{x}\in\mathbb F_2^n:
\langle\mathbf{x},c\rangle=0
\text{ for all }c\in C\},
\]
where $\langle\mathbf{x},c\rangle
=\sum_{i=1}^n x_i c_i$ is the standard inner product.
For $1\le r\le k$, the $r$th generalized Hamming
weight $d_r(C)$ is the minimum support size among
all $r$-dimensional subcodes of $C$. In particular,
$d_1(C)=d$. The sequence
$(d_1(C),\ldots,d_k(C))$ is called the
generalized Hamming weight hierarchy, or simply
the weight hierarchy, of $C$. Introduced by Wei~\cite{Wei1991}, these weights extend the
minimum distance from individual codewords to higher-dimensional
subcodes. Wei's duality theorem relates the weight hierarchies of
$C$ and $C^\perp$, while Helleseth, Kl\o ve, and
Ytrehus~\cite{HellesethKloveYtrehus1992} established further
properties and bounds.

Beyond their role as numerical code invariants,
generalized Hamming weights were used by
Wei~\cite{Wei1991} to characterize the performance
of linear codes on the wire-tap channel of type II
introduced by Ozarow and Wyner~\cite{OzarowWyner1984}.
Forney~\cite{Forney1994} related the equivalent
dimension/length profile to the complexity of
minimal trellis representations of linear block codes.
Relative generalized Hamming weights of nested
linear codes characterize information leakage and
reconstruction thresholds in linear secret-sharing
schemes~\cite{KuriharaUyematsuMatsumoto2012},
with further investigations for Reed--Muller
and affine Cartesian codes
~\cite{GeilMartin2017,Datta2020}.

Determining that hierarchy is nevertheless difficult, even for
familiar algebraic codes. For Reed--Muller codes, Heijnen and
Pellikaan~\cite{HeijnenPellikaan1998} determined the generalized
Hamming weights, and Beelen~\cite{Beelen2019} later obtained a
simplified description.
Related questions have also been investigated for
affine Cartesian codes and projective Reed--Muller codes
\cite{BeelenDatta2018,BeelenDattaGhorpade2022}.
In algebraic geometry codes, Yang, Kumar, and
Stichtenoth~\cite{YangKumarStichtenoth1994} and Tsfasman and
Vl\u{a}du\c{t}~\cite{TsfasmanVladut1995} developed results and
geometric methods for higher weights, while Barbero and
Munuera~\cite{BarberoMunuera2000} determined the complete
weight hierarchies of Hermitian codes. Related investigations
of relative generalized Hamming weights were carried out
by Geil et al.~\cite{GeilMartinMatsumotoRuanoLuo2014}.
For cyclic codes, early work of Feng, Tzeng, and
Wei~\cite{FengTzengWei1992} and Janwa and
Lal~\cite{JanwaLal1997} was followed by investigations of
irreducible, reducible, and cyclotomic families
\cite{YangLiFengLin2015,XiongLiGe2016,LiCyclotomic2018}.
Helleseth and Kumar~\cite{HellesethKumar1995} also determined
the weight hierarchy of the Kasami codes.

A complementary approach constructs linear codes from
carefully chosen subsets of finite fields, using
character sums to analyze codeword weights and
intersections of defining sets with linear subspaces
to investigate higher weights.
This approach has been developed in the work of
Jian, Feng, and Wu~\cite{JianFengWu2017},
Li and Li~\cite{LiLi2021Binary,LiLi2022},
and subsequent studies
~\cite{HeLiao2025,HeWen2026,LiuZhengLuWang2025,LuWangWangZheng2025};
it has also been applied to determine the weight
distributions and complete weight hierarchies of
certain self-orthogonal codes constructed from
defining sets~\cite{MengLiuLiuWangZheng2026}.
Boolean functions and related combinatorial
constructions have provided further families
of linear codes~\cite{Ding2015Designs,Ding2016Boolean},
whose higher weights have also been investigated
~\cite{LiChenQu2022}.
In the binary setting, quadratic forms provide
another useful tool for studying trace codes and
their weight hierarchies
~\cite{GeerVlugt1996,LiQuadratic2021,LiuZhengWang2023},
highlighting the importance of the underlying
algebraic and geometric structures beyond
ordinary weight distributions.

Our starting point is the family of punctured binary linear codes
studied by Wang, Zheng, and Ding~\cite{Wang2021}. Let $f:\mathbb F_{2^m}\to\mathbb F_{2^m}$ be a function
with $f(0)=0$, and let $\Tr_1^m$ denote the absolute trace
from $\mathbb F_{2^m}$ to $\mathbb F_2$.
The function $f$ gives rise to the binary linear code
\[
C(f)=\left\{
\bigl(\Tr_1^m(af(x)+bx)\bigr)_{x\in\mathbb F_{2^m}^*}:
a,b\in\mathbb F_{2^m}\right\},
\]
which has length $2^m-1$ and dimension at most $2m$.
Let $D=\{d_1,d_2,\ldots,d_n\}$ be a nonempty subset of
$\mathbb F_{2^m}^*$.
The coordinate positions of the binary linear code $C(f)$
are indexed by the elements of $\mathbb F_{2^m}^*$.
Define $\overline D=\mathbb F_{2^m}^*\setminus D$.
By deleting the coordinate positions indexed by the
elements of $\overline D$ from $C(f)$ and retaining those
indexed by the elements of $D$, we obtain the punctured code
\begin{equation}
\label{eq:punctured-code}
C(f)^{\overline D}
=\left\{\mathbf c(a,b)
=\bigl(\Tr_1^m(af(d_1)+bd_1),\ldots,
\Tr_1^m(af(d_n)+bd_n)\bigr):
a,b\in\mathbb F_{2^m}\right\}.
\end{equation}
Following the terminology in~\cite{Wang2021},
we call $D$ the position set of the punctured code
$C(f)^{\overline D}$.
Clearly, $C(f)^{\overline D}$ is a binary linear code
of length $n=|D|$ and dimension at most $2m$.
The parameters and weight distribution of
$C(f)^{\overline D}$ depend on both the function $f$
and the position set $D$.
In~\cite{Wang2021}, several families of binary linear codes
with few weights were obtained by carefully choosing
the function $f$ and the position set $D$.
For a given position set $D$, consider the binary
linear code
\[
C_D=\left\{
\bigl(\Tr_1^m(bx)\bigr)_{x\in D}:
b\in\mathbb F_{2^m}\right\},
\]
where $D$ is called the defining set of $C_D$.
The code $C_D$ has length $n$ and dimension at most $m$.
By setting $a=0$ in~\eqref{eq:punctured-code}, we obtain
\(
C_D\subseteq C(f)^{\overline D}.
\)
Since $C_D$ depends only on the position set $D$
and is independent of the function $f$, all punctured
codes of the form~\eqref{eq:punctured-code} with the
same position set $D$ contain a common subcode $C_D$.
The trace-one position set
$D=\{x\in\mathbb F_{2^m}^*:\Tr_1^m(x)=1\}$,
$m\ge2$, is an $(m-1)$-dimensional affine
hyperplane over $\mathbb F_2$.
The binary first-order Reed--Muller code
$\operatorname{RM}(1,m-1)$ is obtained by evaluating
all affine functions on $\mathbb F_2^{m-1}$.
Since the restrictions of the trace-linear
functions to $D$ give precisely all affine
functions on this hyperplane, $C_D$ is
permutation-equivalent to $\operatorname{RM}(1,m-1)$
and has parameters $[2^{m-1},m,2^{m-2}]$.
This affine-function subcode will play a
central role in our approach.

Wang, Zheng, and Ding~\cite{Wang2021} determined the parameters
and ordinary weight distributions of several punctured-code
families, but did not investigate their generalized Hamming
weight hierarchies. The ordinary weight distribution records
the number of codewords of each weight, whereas $d_r(C)$
for $r\ge2$ is the minimum support size among all
$r$-dimensional subcodes. Thus the ordinary weight distribution
alone does not, in general, determine the higher generalized
Hamming weights. This motivates us to investigate how the
algebraic structure of these punctured codes can be used to
determine their complete weight hierarchies, or at least
their initial and terminal generalized Hamming weights.

For trace-one position sets, the affine-function subcode
$C_D$, which is permutation-equivalent to
$\operatorname{RM}(1,m-1)$, provides the starting point
of our approach. We study subcodes of
$C(f)^{\overline D}$ through their images in the
quotient $C(f)^{\overline D}/C_D$, deriving support
bounds and identifying subcodes that attain them.
Since the generator-matrix columns lie in an affine
hyperplane, we use their intersections with linear
subspaces to determine terminal generalized Hamming
weights. These arguments lead to a sufficient
criterion for determining complete weight hierarchies.
For other families, quadratic forms and character
sums provide additional weight information, while
affine subspaces of generator columns yield further
exact terminal generalized Hamming weights.

The main results of this paper are as follows.
We first establish a sufficient affine-subcode
criterion for determining complete generalized
Hamming weight hierarchies and apply it to an
auxiliary family of binary defining-set codes
$C_{D_{s,\ell}}$, obtaining their complete
hierarchies for all $s\ge2$ and $\ell\ge1$.
By establishing permutation equivalences with
suitable members of this auxiliary family,
we determine the complete weight hierarchies
of two families of punctured codes associated
with $f(x)=x^{2^s+1}$ and
$f(x)=x^{t_1}+x^{t_2}$.
Using quadratic-form techniques and the
affine-subcode criterion, we further determine
the complete weight hierarchies of punctured
codes associated with
$f(x)=\Tr_s^m(x^{2^s+1})$
and quadratic extensions of first-order
Reed--Muller codes, with the latter expressed
in terms of the ranks of their polar forms.
Finally, for punctured codes with
cyclotomic-class position sets, we determine
the complete weight hierarchy when $3\mid t$
and $h>1$, and the first two generalized
Hamming weights when $3\nmid t$.

The remainder of the paper is organized as follows.
Section~\ref{sec:preliminaries} recalls the notation
and preliminary results used throughout the paper.
Section~\ref{sec:affine-subcode} establishes the
affine-subcode criterion and determines the complete
weight hierarchy of an auxiliary family of
defining-set codes.
Section~\ref{sec:punctured-applications} applies
these results to several families of punctured codes
and quadratic extensions of first-order Reed--Muller
codes.
Section~\ref{sec:lines} investigates punctured codes
with cyclotomic-class position sets, determining
complete or partial weight hierarchies under
different conditions.
The paper concludes in Section~\ref{sec:conclusion}.


\section{Preliminaries}
\label{sec:preliminaries}

In this section, we fix our notation and recall some basic
results on generalized Hamming weights, affine subspaces,
Reed--Muller codes, quadratic forms, and character sums
that will be used in the sequel.

\subsection{Notation}

Throughout the paper, unless otherwise stated, we use the following notation.
\begin{itemize}
\setlength{\itemsep}{2pt}
\setlength{\parsep}{0pt}
\item $\F_{2^m}$ denotes the finite field with $2^m$ elements, and
      $\F_{2^m}^*=\F_{2^m}\setminus\{0\}$.
\item For a positive integer $N$, $\F_2^N$ denotes the
      $N$-dimensional vector space over $\F_2$.
\item For $u\mid v$, $\Tr_u^v$ denotes the trace map from $\F_{2^v}$ to $\F_{2^u}$. In particular, $\Tr_1^v$ is the absolute trace. The transitivity of the trace gives
$\Tr_u^w=\Tr_u^v\circ\Tr_v^w$
whenever $u\mid v\mid w$.
\item All codes are binary and linear. For a code $C$, we use $n$, $k$, and $d_H(C)$ for its length, dimension, and minimum Hamming distance, respectively.

\item The Hamming weight of a vector $c$ is denoted by $\wt_H(c)$.
      We write $U\subseteq C$ when $U$ is a linear subcode of $C$.
\item Boldface symbols such as $\mathbf a$, $\mathbf u$, and
      $\mathbf g_i$ denote coefficient vectors or generator-matrix
      columns. Unless specified otherwise, codewords are denoted by
      ordinary italic letters.
\end{itemize}

\subsection{Generalized Hamming Weights and Basic Properties}

For a subcode $U\subseteq C$, define its support by
\(
\operatorname{Supp}(U)
=\{i:\exists\,c\in U\text{ such that }c_i\ne 0\}.
\)
According to~\cite{Wei1991}, for $1\leq r\leq k$,
the $r$th generalized Hamming weight of a binary
$[n,k]$ linear code $C$ is defined as
\[
d_r(C)=\min_{\substack{U\subseteq C\\\dim U=r}}
|\operatorname{Supp}(U)|.
\]
The sequence
$\mathcal H(C)=(d_1(C),\ldots,d_k(C))$
is called the \emph{weight hierarchy} of $C$.
In particular, $d_1(C)=d_H(C)$.

The following lemma relates the support size of a binary
linear subcode to the Hamming weights of its codewords.

\begin{lemma}[\cite{TsfasmanVladut1995}]
\label{lem:support-average}
Let $C$ be a binary linear code and $U\subseteq C$
be an $r$-dimensional subcode, where $r\geq 1$.
Then
\begin{equation}
\label{eq:support-weight}
|\operatorname{Supp}(U)|
=2^{1-r}\sum_{c\in U}\operatorname{wt}_H(c).
\end{equation}
\end{lemma}

A lower bound on generalized Hamming weights
in terms of the minimum Hamming distance can be
obtained from the classical Griesmer bound.

\begin{lemma}[\cite{Nogin1993}]
Let $C$ be a binary $[n,k,d]$ linear code.
Then, for $1\leq r\leq k$, we have
\begin{equation}
\label{eq:generalized-griesmer}
d_r(C)\geq
\sum_{i=0}^{r-1}
\left\lceil\frac{d}{2^i}\right\rceil.
\end{equation}
\end{lemma}

Generalized Hamming weights can also be determined
by investigating the intersections of generator-matrix
columns with linear subspaces.
This geometric characterization was given
in~\cite{TsfasmanVladut1995} in terms of
projective systems.
Since each nonzero vector over $\mathbb F_2$
uniquely represents a projective point,
the characterization can be reformulated as follows.

\begin{lemma}\label{lem:column-intersection}
Let $C$ be a binary $[n,k]$ linear code with
a full-rank generator matrix
$G=(\mathbf g_1,\ldots,\mathbf g_n)$,
where $\mathbf g_i\in\mathbb F_2^k$ are nonzero
column vectors. Then, for $1\leq r\leq k$,
\begin{equation}
\label{eq:column-intersection}
d_r(C)=n-
\max_{\substack{H\subseteq\mathbb F_2^k\\
\dim H=k-r}}
|\{i:\mathbf g_i\in H\}|,
\end{equation}
where the maximum is taken over all $(k-r)$-dimensional
linear subspaces $H$ of $\mathbb F_2^k$.
\end{lemma}

\begin{proof}
Since $G$ has rank $k$, the map
$\mathbf a\mapsto\mathbf aG$ is a linear isomorphism
from $\mathbb F_2^k$ onto $C$.
Thus every $r$-dimensional subcode $U\subseteq C$
corresponds uniquely to an $r$-dimensional subspace
$V\subseteq\mathbb F_2^k$ such that
$U=\{\mathbf aG:\mathbf a\in V\}$.
The $i$th coordinate vanishes on every codeword
of $U$ precisely when $\mathbf a\mathbf g_i=0$
for all $\mathbf a\in V$, which is equivalent to
$\mathbf g_i\in V^\perp$.
Consequently,
\[
|\operatorname{Supp}(U)|
=n-\bigl|\{i:\mathbf g_i\in V^\perp\}\bigr|.
\]
As $V$ ranges over all $r$-dimensional subspaces
of $\mathbb F_2^k$, its orthogonal complement
$V^\perp$ ranges over all $(k-r)$-dimensional
subspaces.
Minimizing $|\operatorname{Supp}(U)|$ therefore
gives~\eqref{eq:column-intersection}.
\end{proof}

\subsection{Affine Subspaces}
An affine subspace of $\F_2^N$ is a set
$x_0+W=\{x_0+w:w\in W\}$, where
$x_0\in\F_2^N$ and $W\subseteq\F_2^N$
is a linear subspace. Its dimension is
$\dim W$, and it is called an
\emph{affine hyperplane} when $\dim W=N-1$.

The following lemma describes the intersections
of an affine hyperplane with linear subspaces
and the linear spans of its affine subspaces.

\begin{lemma}\label{lem:affine-hyperplane-intersection}
Let $\lambda:\F_2^N\to\F_2$ be a nonzero linear
map and let $A=\{x\in\F_2^N:\lambda(x)=1\}$.
Then the following statements hold.

\begin{enumerate}
\item[(i)]
For any $j$-dimensional linear subspace
$H\subseteq\F_2^N$ with $j\geq 1$, we have
\(
|A\cap H|\in\{0,2^{j-1}\}.
\)
If $A\cap H\ne\varnothing$, then $A\cap H$
is a $(j-1)$-dimensional affine subspace of $H$.

\item[(ii)]
For any $t$-dimensional affine subspace
$B=x_0+W$ contained in $A$, we have
\(
\operatorname{span}_{\F_2}(B)
=W\oplus\operatorname{span}_{\F_2}\{x_0\},
\)
and hence
\(
\dim\operatorname{span}_{\F_2}(B)=t+1
\)
and
\(
\operatorname{span}_{\F_2}(B)\cap A=B.
\)
\end{enumerate}
\end{lemma}

\begin{proof}
(i) If $\lambda|_H=0$, then $\lambda(x)=0$
for every $x\in H$, so $A\cap H=\varnothing$.
Otherwise, $\lambda|_H$ is a nonzero linear
map from $H$ to $\F_2$ and hence is surjective.
Choose $x_0\in H$ such that $\lambda(x_0)=1$.
Then
\(
A\cap H=x_0+\ker(\lambda|_H).
\)
Since $\dim H=j$ and $\lambda|_H$ has rank one,
the rank-nullity theorem gives
$\dim\ker(\lambda|_H)=j-1$.
Consequently, $A\cap H$ is a
$(j-1)$-dimensional affine subspace of $H$
with cardinality $2^{j-1}$.

(ii) Since $B=x_0+W\subseteq A$, we have
$\lambda(x_0)=1$ and, for every $w\in W$,
\(
\lambda(w)=\lambda(x_0+w)+\lambda(x_0)=0.
\)
Thus $W\subseteq\ker(\lambda)$ and $x_0\notin W$.
Consequently,
\(
H=\operatorname{span}_{\F_2}(B)
=W\oplus\operatorname{span}_{\F_2}\{x_0\},
\)
and $\dim H=\dim W+1=t+1$.
Since every $x\in H$ can be written as
$x=w+\alpha x_0$ with $w\in W$ and $\alpha\in\F_2$,
we have
\(
\lambda(x)=\lambda(w)+\alpha\lambda(x_0)=\alpha.
\)
Hence
\(
H\cap A=x_0+W=B.
\)
\end{proof}

For positive integers $u$ and $v$ with $u\mid v$,
the relative trace $\Tr_u^v:\F_{2^v}\to\F_{2^u}$
is surjective, and the trace pairing
$(a,x)\mapsto\Tr_u^v(ax)$ is nondegenerate
over $\F_{2^u}$.
Applying Lemma~\ref{lem:affine-hyperplane-intersection}
to the absolute trace, we obtain the following
properties of the trace-one set.

\begin{lemma}\label{lem:trace-one-set}
Let $s$ be a positive integer and let
\(
\mathcal A=\{v\in\F_{2^s}:\Tr_1^s(v)=1\}.
\)
Then the following statements hold.

\begin{enumerate}
\item[(i)]
$\mathcal A$ is an $(s-1)$-dimensional affine
hyperplane over $\F_2$, and
\(
\operatorname{span}_{\F_2}(\mathcal A)
=\F_{2^s}.
\)

\item[(ii)]
For any $b\in\F_{2^s}$, if $\Tr_1^s(bv)=0$
for all $v\in\mathcal A$, then $\Tr_1^s(bv)=0$
for all $v\in\F_{2^s}$, and hence $b=0$.
\end{enumerate}
\end{lemma}

\begin{proof}
(i) Since $\Tr_1^s$ is a nonzero $\F_2$-linear map, $\mathcal A$ is an $(s-1)$-dimensional
affine hyperplane over $\F_2$.
For any $v_0\in\mathcal A$, we have
\(
\mathcal A=v_0+\ker(\Tr_1^s).
\)
By Lemma~\ref{lem:affine-hyperplane-intersection}(ii),
\(
\operatorname{span}_{\F_2}(\mathcal A)
=\ker(\Tr_1^s)\oplus
\operatorname{span}_{\F_2}\{v_0\}
=\F_{2^s}.
\)

(ii) By (i), we may choose an $\F_2$-basis
$\{v_1,\ldots,v_s\}$ of $\F_{2^s}$ contained
in $\mathcal A$.
For any $v\in\F_{2^s}$, there exist unique
coefficients $a_1,\ldots,a_s\in\F_2$ such that
\(
v=\sum_{i=1}^s a_i v_i.
\)
Since $\Tr_1^s(bv_i)=0$ for every $1\leq i\leq s$,
we have
\[
\Tr_1^s(bv)
=\Tr_1^s\left(b\sum_{i=1}^s a_i v_i\right)
=\sum_{i=1}^s a_i\Tr_1^s(bv_i)
=0.
\]
By the nondegeneracy of the trace pairing,
we obtain $b=0$.
\end{proof}

\subsection{Reed--Muller Codes}

According to~\cite{Carlet2021,MacWilliamsSloane1977},
every Boolean function $g:\F_2^N\to\F_2$ has a unique
algebraic normal form (ANF) with coefficients
$a_I\in\F_2$, given by
\[
g(x_1,\ldots,x_N)
=\sum_{I\subseteq\{1,\ldots,N\}}
a_I\prod_{i\in I}x_i,
\]
where the empty product is $1$. Its algebraic
degree is the largest $|I|$ with $a_I\ne0$
when $g\ne0$. Functions of degree at most one
are affine, while those of degree two are
quadratic Boolean functions.
Write $\F_2^N=\{x_1,x_2,\ldots,x_{2^N}\}$ with
its elements in a fixed order.
The evaluation vector of a Boolean function
$g:\F_2^N\to\F_2$ is
\mbox{$(g(x))_{x\in\F_2^N}
=(g(x_1),g(x_2),\ldots,g(x_{2^N}))
\in\F_2^{2^N}$}.
Since a Boolean function is uniquely determined by
its values on $\F_2^N$, there is a one-to-one
correspondence between Boolean functions on $\F_2^N$
and vectors in $\F_2^{2^N}$.
Moreover, this correspondence preserves addition
and scalar multiplication.
Throughout this paper, when considering linear codes
constructed from Boolean functions, we identify
each Boolean function with its evaluation vector
on the corresponding position set.

According to~\cite{MacWilliamsSloane1977,
DelsarteGoethalsMacWilliams1970,Assmus1992},
for $0\leq t\leq N$, the binary Reed--Muller code
of order $t$, denoted by $\RM(t,N)$, is defined as
\[
\RM(t,N)=
\left\{
(g(x))_{x\in\F_2^N}:
g:\F_2^N\to\F_2,\ \deg(g)\leq t
\right\}.
\]
The complete generalized Hamming weight hierarchies
of Reed--Muller codes were determined
by Heijnen and Pellikaan
in~\cite{HeijnenPellikaan1998}.
In particular, the binary first-order Reed--Muller
code is given by
\[
\RM(1,N)=
\left\{
\left(a_0+\sum_{i=1}^N a_i x_i\right)_{x\in\F_2^N}:
a_0,a_1,\ldots,a_N\in\F_2
\right\},
\]
where $x=(x_1,\ldots,x_N)$.
Thus $\RM(1,N)$ consists of all affine Boolean
functions on $\F_2^N$ and has parameters
$[2^N,N+1,2^{N-1}]$ for $N\geq 1$.
Since every nonconstant affine Boolean function
is balanced, the nonzero codewords of $\RM(1,N)$
have Hamming weight either $2^{N-1}$ or $2^N$,
with the latter attained only by the all-one vector.

Two linear codes are said to be permutation-equivalent
if one can be obtained from the other by a permutation
of coordinate positions.
Since a coordinate permutation preserves the dimension
and support size of every subcode, permutation-equivalent
codes have the same parameters, weight distribution,
and generalized Hamming weight hierarchy.
The following lemma establishes a permutation equivalence
between a binary defining-set code with a trace-one
defining set and a first-order Reed--Muller code.

\begin{lemma}\label{lem:trace-one-RM}
Let $m\ge2$, and put
$D=\{x\in\F_{2^m}^*:\Tr_1^m(x)=1\}$.
Then
\(
C_D=\left\{\bigl(\Tr_1^m(bx)\bigr)_{x\in D}:
b\in\F_{2^m}\right\}
\)
is permutation-equivalent to
$\operatorname{RM}(1,m-1)$.
Consequently, $C_D$ has parameters
$[2^{m-1},m,2^{m-2}]$.
\end{lemma}

\begin{proof}
Let $H=\ker(\Tr_1^m)$ and choose $x_0\in D$.
Since $D=x_0+H$ is an affine hyperplane
of dimension $m-1$, we have
$|D|=2^{m-1}$ and
$\operatorname{span}_{\F_2}(D)=\F_{2^m}$.
For any $b\in\F_{2^m}$ and $h\in H$,
\(
\Tr_1^m(b(x_0+h))
=\Tr_1^m(bh)+\Tr_1^m(bx_0),
\)
so the restriction of $x\mapsto\Tr_1^m(bx)$
to $D$ is an affine function. If $\Tr_1^m(bx)=0$ for every $x\in D$,
then $b=0$ by Lemma~\ref{lem:trace-one-set}(ii).
Thus the evaluation map is injective,
and $\dim C_D=m$. Since the space of all affine
functions on $D$ also has dimension
$1+\dim H=m$, these restrictions give
precisely all affine functions on $D$.
Thus $C_D$ is permutation-equivalent to
$\operatorname{RM}(1,m-1)$ and has parameters
$[2^{m-1},m,2^{m-2}]$.
\end{proof}

\subsection{Quadratic Forms and Character Sums}

Let $V$ be an $N$-dimensional vector space
over $\F_{2^s}$.
A map $B:V\times V\to\F_{2^s}$ is called
a \emph{bilinear form} if it is $\F_{2^s}$-linear
in each variable when the other variable is fixed.
A bilinear form $B$ is called \emph{alternating}
if $B(x,x)=0$ for every $x\in V$.
For a function $g:V\to\F_{2^s}$ and $x,y\in V$,
define
\[
B_g(x,y)=g(x+y)-g(x)-g(y)+g(0).
\]
In general, $B_g$ is not necessarily bilinear.

A function $Q:V\to\F_{2^s}$ is called a
\emph{quadratic form} if
$Q(ax)=a^2Q(x)$ for all
$a\in\F_{2^s}$ and $x\in V$, and
$B_Q$ is a bilinear form over $\F_{2^s}$.
Since $Q(0)=0$, the polar form of $Q$ is given by
\(
B_Q(x,y)=Q(x+y)-Q(x)-Q(y).
\)
The radical of $B_Q$ is defined by
\(
\operatorname{Rad}(B_Q)
=\{x\in V:B_Q(x,y)=0
\text{ for all }y\in V\},
\)
and its rank is defined by
\(
\operatorname{rank}(B_Q)
=N-\dim_{\F_{2^s}}\operatorname{Rad}(B_Q).
\)
Since $B_Q(x,x)=0$ for every $x\in V$,
$B_Q$ is an alternating bilinear form
and hence has even rank.

For a quadratic Boolean function
$Q:\F_2^N\to\F_2$, the constant term $Q(0)$
is not necessarily zero.
Since $\F_2$ has characteristic two,
its polar form is given by
\(
B_Q(x,y)=Q(x+y)+Q(x)+Q(y)+Q(0),
\)
which is an alternating bilinear form over $\F_2$.
For any affine Boolean function
$\varphi:\F_2^N\to\F_2$, we have
$B_\varphi(x,y)=0$ for all $x,y\in\F_2^N$.
Consequently,
\(
B_{Q+\varphi}(x,y)=B_Q(x,y).
\)
Thus adding an affine Boolean function to $Q$
does not change its polar form or its rank.

\begin{lemma}[\cite{Wan2003,GeerVlugt1996}]
\label{lem:quadratic-normal-form}
Let $Q:V\to\F_{2^s}$ be a quadratic form
on an $N$-dimensional vector space $V$
over $\F_{2^s}$, with
$\operatorname{rank}(B_Q)=2h$.
There exist $\F_{2^s}$-linear coordinates
$u_i,v_i$ ($1\le i\le h$) and
$z_j$ ($1\le j\le N-2h$) in which
\[
Q=\sum_{i=1}^{h}
(u_iv_i+\alpha_i u_i^2+\beta_i v_i^2)
+\sum_{j=1}^{N-2h}\gamma_jz_j^2,
\]
where $\alpha_i,\beta_i,\gamma_j\in\F_{2^s}$.
\end{lemma}

In the binary case $s=1$, the square
terms in Lemma~\ref{lem:quadratic-normal-form}
are linear since $u^2=u$ for $u\in\F_2$.
Consequently, after an invertible binary
linear change of coordinates, any quadratic
Boolean function with polar rank $2h$
can be written as
$Q=\sum_{i=1}^h u_iv_i+\ell_0$,
where $\ell_0$ is an affine Boolean function.
Quadratic forms and alternating bilinear
forms have also been used to investigate
codes lying between first- and second-order
Reed--Muller codes~\cite{Goethals1976}.

For $s\geq 1$, the canonical additive character
$\chi$ of $\F_{2^s}$ is defined for all
$z\in\F_{2^s}$ by
\(
\chi(z)=(-1)^{\Tr_1^s(z)}.
\)
For any $a\in\F_{2^s}$, the following orthogonality
relation holds:
\begin{equation}\label{eq:character-orthogonality}
\sum_{x\in\F_{2^s}}\chi(ax)=
\begin{cases}
2^s,&\text{if }a=0,\\
0,&\text{if }a\ne 0.
\end{cases}
\end{equation}

The following lemma gives the possible values of
the character sums associated with quadratic forms
in terms of the ranks of their polar forms.

\begin{lemma}[\cite{Carlet2021}]
\label{lem:quadratic-character-sum}
Let $Q:\F_{2^s}^N\to\F_{2^s}$ be a
quadratic form with
$\operatorname{rank}(B_Q)=2h$.
For every $\F_{2^s}$-affine function
$\varphi:\F_{2^s}^N\to\F_{2^s}$, we have
\[
\sum_{x\in\F_{2^s}^N}
(-1)^{\Tr_1^s(Q(x)+\varphi(x))}
\in\{0,\pm2^{s(N-h)}\}.
\]
\end{lemma}

For a binary vector $c=(c_1,\ldots,c_n)$,
put $S(c)=\sum_{i=1}^n(-1)^{c_i}$, so that
$\wt_H(c)=\frac{n-S(c)}{2}$.
In particular, for a position set
$D\subseteq\F_{2^m}^*$ and
$a,b\in\F_{2^m}$, define
\[
S_D(a,b)=\sum_{x\in D}
(-1)^{\Tr_1^m(af(x)+bx)}.
\]
The corresponding codeword of
$C(f)^{\overline D}$ then has Hamming weight
$\frac{|D|-S_D(a,b)}{2}$.

\section{An Affine-Subcode Criterion and Auxiliary Codes}
\label{sec:affine-subcode}

In this section, we establish a sufficient criterion for determining
the complete generalized Hamming weight hierarchy of a binary
linear code and apply it to an auxiliary family of defining-set
codes. This auxiliary family also provides a common model for
the punctured codes considered in the next section.

\subsection{An Affine-Subcode Criterion}

We first combine the generator-column characterization
with the affine-hyperplane intersection property
from Section~2 to determine terminal generalized
Hamming weights under suitable geometric conditions.
Using these results together with support bounds
derived from a quotient-space argument, we establish
a sufficient criterion for determining the complete
weight hierarchy.

\begin{proposition}
\label{prop:affine-tail}
Let \(C\) be a binary \([n,k]\) linear code containing the all-one
vector. Suppose that the columns of a generator matrix of \(C\)
are pairwise distinct and that the column set contains a
\(\rho\)-dimensional affine subspace of \(\F_2^k\), where
\(0\le\rho\le k-1\). Then, for $\max\{1,k-\rho-1\}\leq r<k$, we have
\begin{equation}
\label{eq:affine-tail}
d_r(C)=n-2^{k-r-1}.
\end{equation}
Moreover, $d_k(C)=n$.
\end{proposition}

\begin{proof}
Let \(G=(\mathbf g_1,\ldots,\mathbf g_n)\)
be a full-rank generator matrix of \(C\).
Since \(C\) contains the all-one vector,
there exists a nonzero row vector
\(\mathbf a\in\F_2^k\) such that
\(\mathbf aG=(1,\ldots,1)\), so all columns
of \(G\) lie in the affine hyperplane
\(\mathcal A=\{\mathbf x\in\F_2^k:
\mathbf a\mathbf x=1\}\).
For \(1\le r<k\), put \(j=k-r\).
By Lemma~\ref{lem:affine-hyperplane-intersection},
every \(j\)-dimensional linear subspace
\(H\subseteq\F_2^k\) intersects
\(\mathcal A\) in at most \(2^{j-1}\)
points. Since the generator columns
are pairwise distinct, \(H\) contains
at most \(2^{j-1}\) columns of \(G\),
and Lemma~\ref{lem:column-intersection}
therefore gives
\(d_r(C)\ge n-2^{k-r-1}\).

To attain this bound, suppose that
\(\max\{1,k-\rho-1\}\le r<k\), or equivalently,
\(1\le j\le\min\{\rho+1,k-1\}\).
Since the column set of $G$ contains a
$\rho$-dimensional affine subspace and
$j-1\le\rho$, we may choose a
$(j-1)$-dimensional affine subspace
$B_j\subseteq A$ contained in the column set.
As $0\notin A$, its linear span
$H_j=\operatorname{span}_{\F_2}(B_j)$
has dimension $j$ and satisfies
$H_j\cap A=B_j$.
Thus $H_j$ contains exactly $2^{j-1}$
generator columns, and Lemma~\ref{lem:column-intersection}
yields
$d_r(C)=n-2^{k-r-1}$.
The presence of the all-one vector
also gives \(d_k(C)=n\), completing
the proof.
\end{proof}

\begin{theorem}
\label{thm:affine-subcode}
Let \(C\) be a binary \([n,k,d]\) linear code containing the
all-one vector, where \(d<\frac{n}{2}\). Suppose that the columns
of a generator matrix of \(C\) are pairwise distinct and that
the column set contains a \(\rho\)-dimensional affine subspace
of \(\F_2^k\). Suppose that there exist two subcodes $L,U\subseteq C$
with $\dim U=k-\rho-1$ satisfying the following
conditions:
\begin{enumerate}
\setlength{\itemsep}{0pt}
\setlength{\parsep}{0pt}
\item[(i)] $d_H(L)\geq\frac{n}{2}$ and
$1\leq k-\dim L\leq\rho\leq\dim L-1$.
\item[(ii)] $U+L=C$, where
$U+L=\{u+l:u\in U,\ l\in L\}$.
\item[(iii)] Every codeword in $U\setminus L$ has
Hamming weight $d$.
\item[(iv)] Every nonzero codeword in $U\cap L$
has Hamming weight $\frac{n}{2}$.
\end{enumerate}
Put $A=k-\dim L$ and $R=k-\rho-1$.
Then the complete generalized Hamming weight hierarchy
of $C$ is given by
\begin{equation}
\label{eq:unified-ghw}
d_r(C)=
\begin{cases}
\displaystyle\frac{(2^r-1)d}{2^{r-1}},
&\text{if }1\leq r\leq A,\\[6pt]
\displaystyle 2d+\frac{n-2d}{2^A}-\frac{n}{2^r},
&\text{if }A<r\leq R,\\[6pt]
n-2^{k-r-1},
&\text{if }R<r<k,\\[4pt]
n,
&\text{if }r=k.
\end{cases}
\end{equation}
\end{theorem}

\begin{proof}
Let $\pi:C\to C/L$ be the natural quotient map.
For any $r$-dimensional subcode $V\subseteq C$,
put $p=\dim\pi(V)$.
Since $\pi(V)\subseteq C/L$ and
$\dim(C/L)=A$, we have
$0\leq p\leq\min\{r,A\}$.
Moreover, $\ker(\pi|_V)=V\cap L$, so the
rank-nullity theorem gives
$\dim(V\cap L)=r-p$.
Hence, among the nonzero codewords of $V$,
exactly $2^{r-p}-1$ belong to $L$ and have
Hamming weight at least $\frac{n}{2}$
by condition~(i), while the remaining
$2^r-2^{r-p}$ codewords have Hamming weight
at least $d$.
By Lemma~\ref{lem:support-average}, we have
\[
|\Supp(V)|\geq
2^{1-r}\left[(2^{r-p}-1)\frac{n}{2}
+(2^r-2^{r-p})d\right]
=2d+\frac{n-2d}{2^p}-\frac{n}{2^r}.
\]
Since $d<\frac{n}{2}$, the right-hand side
decreases with $p$.
For $1\leq r\leq A$, we have $p\leq r$,
and hence
\(
|\Supp(V)|\geq
2d+\frac{n-2d}{2^r}-\frac{n}{2^r}
=\frac{(2^r-1)d}{2^{r-1}}.
\)
Consequently,
\(
d_r(C)\geq\frac{(2^r-1)d}{2^{r-1}}.
\)
For $A<r\leq R$, we have $p\leq A$,
and hence
\(
|\Supp(V)|\geq
2d+\frac{n-2d}{2^A}-\frac{n}{2^r}.
\)
Consequently,
\(
d_r(C)\geq
2d+\frac{n-2d}{2^A}-\frac{n}{2^r}.
\)

We next show that these lower bounds are attained.
By condition~(ii), $\pi(U)=C/L$.
Since $\dim U=R$ and $\dim(C/L)=A$,
the rank-nullity theorem gives
$\dim(U\cap L)=R-A$.
Choose a complement $W$ of $U\cap L$ in $U$.
Then
\(
U=W\oplus(U\cap L),
\)
and hence $\dim W=A$ and $W\cap L=\{0\}$.
For $1\leq r\leq A$, let $V_r$ be an
$r$-dimensional subspace of $W$.
Since $W\cap L=\{0\}$, every nonzero codeword
of $V_r$ belongs to $U\setminus L$ and has
Hamming weight $d$ by condition~(iii).
By Lemma~\ref{lem:support-average}, we have
\[
|\Supp(V_r)|
=\frac{(2^r-1)d}{2^{r-1}}.
\]
For $A<r\leq R$, choose a subspace
$T\subseteq U\cap L$ with $\dim T=r-A$
and put $V_r=W\oplus T$.
Then $\dim V_r=r$ and $V_r\cap L=T$.
By conditions~(iii) and~(iv), every codeword
in $V_r\setminus T$ has Hamming weight $d$,
and every nonzero codeword in $T$ has
Hamming weight $\frac{n}{2}$.
By Lemma~\ref{lem:support-average}, we obtain
\[
|\Supp(V_r)|
=2^{1-r}\left[
(2^{r-A}-1)\frac{n}{2}
+(2^r-2^{r-A})d\right]
=2d+\frac{n-2d}{2^A}-\frac{n}{2^r}.
\]
Thus the lower bounds in the first two ranges
of~\eqref{eq:unified-ghw} are attained.
For $R<r<k$, Proposition~\ref{prop:affine-tail}
gives $d_r(C)=n-2^{k-r-1}$ and also gives
$d_k(C)=n$.
This completes the proof.
\end{proof}

\subsection{An Auxiliary Defining-Set Code}

Motivated by the trace-one position sets considered
in~\cite{Wang2021}, we construct an auxiliary family
of binary defining-set codes based on a Cartesian-product
structure, which will be used to verify the hypotheses
of Theorem~\ref{thm:affine-subcode}.

Let $s\ge2$ and $\ell\ge1$, and set
\(
\mathcal A=\{v\in\F_{2^s}:\Tr_1^s(v)=1\},
\,
\Omega=\F_{2^s}^\ell\times\mathcal A.
\)
For $\boldsymbol{u}=(u_1,\ldots,u_\ell)
\in\F_{2^s}^\ell$ and $v\in\mathcal A$, define
\[
\mathbf d(\mathbf u,v)
=(u_1v,\ldots,u_\ell v,u_1,\ldots,u_\ell,v)
\in\F_{2^s}^{2\ell+1},
\]
and let
$D_{s,\ell}
=\{\mathbf d(\mathbf u,v):(\mathbf u,v)\in\Omega\}$.
Since the last $\ell+1$ coordinates of
$\mathbf d(\mathbf u,v)$ determine $(\mathbf u,v)$
uniquely, this map is injective, and hence
$|D_{s,\ell}|=|\Omega|=2^{(\ell+1)s-1}$.

Let $\boldsymbol{\lambda}=(\mathbf a,\mathbf b,c)$,
where $\mathbf a=(a_1,\ldots,a_\ell)$ and
$\mathbf b=(b_1,\ldots,b_\ell)$ are vectors in
$\F_{2^s}^\ell$, and $c\in\F_{2^s}$.
By the definition of $\mathbf d(\mathbf u,v)$,
we have
\(
\boldsymbol{\lambda}\cdot\mathbf d(\mathbf u,v)
=\sum_{i=1}^{\ell}a_i u_i v
+\sum_{i=1}^{\ell}b_i u_i+cv
=(v\mathbf a+\mathbf b)\cdot\mathbf u+cv.
\)
Hence the associated binary defining-set code
$C_{D_{s,\ell}}$ is the image of the
trace-evaluation map
$\Psi:\F_{2^s}^{2\ell+1}\to\F_2^{|\Omega|}$
defined by
\[
\Psi(\mathbf a,\mathbf b,c)
=\bigl(\Tr_1^s((v\mathbf a+\mathbf b)
\cdot\mathbf u+cv)\bigr)_{(\mathbf u,v)\in\Omega}.
\]
Throughout this subsection, put
\(
N=(\ell+1)s-1,\,
n=2^N,\,
d=2^{\ell s-1}(2^{s-1}-1).
\)
Let
\[
L=\{\Psi(\mathbf{0},\mathbf{b},c):
\mathbf{b}\in\F_{2^s}^\ell,\ c\in\F_{2^s}\}.
\]
We first determine the parameters of
$C_{D_{s,\ell}}$ and establish the permutation
equivalence between $L$ and $\RM(1,N)$.

\begin{lemma}\label{lem:auxiliary-parameters}
The code $C_{D_{s,\ell}}$ is a binary
$[n,(2\ell+1)s,d]$ linear code, and $L$ is
permutation-equivalent to $\RM(1,N)$.
In particular, $\dim L=N+1$, $d_H(L)=\frac{n}{2}$,
and $L$ contains the all-one vector.
\end{lemma}

\begin{proof}
Since $\mathcal A$ is an $(s-1)$-dimensional
affine hyperplane over $\F_2$,
the set $\Omega=\F_{2^s}^\ell\times\mathcal A$
is an $N$-dimensional binary affine space,
and hence $n=|\Omega|=2^N$.
Fix $v_0\in\mathcal A$ and let
$\{h_1,\ldots,h_{s-1}\}$ and
$\{\xi_1,\ldots,\xi_s\}$ be $\F_2$-bases
of $\ker(\Tr_1^s)$ and $\F_{2^s}$, respectively.
For every $(\mathbf u,v)\in\Omega$,
there exist unique binary coefficients
$\alpha_{ij}$ and $\beta_j$ such that
\(
u_i=\sum_{j=1}^s\alpha_{ij}\xi_j,
\,
v=v_0+\sum_{j=1}^{s-1}\beta_jh_j.
\)
By the linearity of the trace map, we have
\[
\Tr_1^s(\mathbf b\cdot\mathbf u+cv)
=\Tr_1^s(cv_0)
+\sum_{i=1}^{\ell}\sum_{j=1}^s
\alpha_{ij}\Tr_1^s(b_i\xi_j)
+\sum_{j=1}^{s-1}\beta_j\Tr_1^s(ch_j).
\]
For fixed $\mathbf b$ and $c$, the right-hand side
is an affine Boolean function in the
$\ell s+s-1=N$ binary variables
$\alpha_{ij}$ and $\beta_j$.
Therefore, after reindexing the coordinates
by these binary variables, we have
$L\subseteq\RM(1,N)$.
To establish equality, suppose that
$\Psi(\mathbf{0},\mathbf{b},c)=\mathbf{0}$.
Taking $\mathbf{u}=\mathbf{0}$ yields
$\Tr_1^s(cv)=0$ for every $v\in\mathcal A$.
By Lemma~\ref{lem:trace-one-set}(ii), we have $c=0$.
Consequently,
$\Tr_1^s(\mathbf{b}\cdot\mathbf{u})=0$
for all $\mathbf{u}\in\F_{2^s}^\ell$.
By the nondegeneracy of the trace pairing,
we obtain $\mathbf{b}=\mathbf{0}$.
Thus the evaluation map defining $L$ is injective,
and
\[
\dim L=(\ell+1)s=N+1=\dim\RM(1,N).
\]
Together with the preceding inclusion,
this establishes the permutation equivalence
$L\sim\RM(1,N)$, and hence
$d_H(L)=d_H(\RM(1,N))=2^{N-1}$.
Moreover, since $\Tr_1^s(v)=1$ for every
$v\in\mathcal A$, the codeword
$\Psi(\mathbf{0},\mathbf{0},1)$
is the all-one vector and belongs to $L$.

To determine the minimum distance of $C_{D_{s,\ell}}$,
partition $\Omega$ into $2^{s-1}$ disjoint subsets
$\F_{2^s}^\ell\times\{v\}$, indexed by
$v\in\mathcal A$.
For $\mathbf{a}\ne\mathbf{0}$, if
$v_1\mathbf{a}+\mathbf{b}
=v_2\mathbf{a}+\mathbf{b}=\mathbf{0}$,
then $(v_1+v_2)\mathbf{a}=\mathbf{0}$,
which implies $v_1=v_2$.
Thus the equation
$v\mathbf{a}+\mathbf{b}=\mathbf{0}$
has at most one solution in $\mathcal A$.
For each $v\in\mathcal A$ satisfying
$v\mathbf{a}+\mathbf{b}\ne\mathbf{0}$,
the nondegeneracy of the trace pairing implies
that the function
\(
\mathbf{u}\longmapsto
\Tr_1^s\bigl((v\mathbf{a}+\mathbf{b})
\cdot\mathbf{u}+cv\bigr)
\)
is a nonconstant affine Boolean function
and hence has Hamming weight $2^{\ell s-1}$.
Since $|\mathcal A|=2^{s-1}$, we obtain
\[
\wt_H(\Psi(\mathbf{a},\mathbf{b},c))
\geq 2^{\ell s-1}(2^{s-1}-1).
\]
Equality is attained by choosing
$v_0\in\mathcal A$, any
$\mathbf{a}\ne\mathbf{0}$,
$\mathbf{b}=v_0\mathbf{a}$, and $c=0$.
Indeed, $v\mathbf{a}+\mathbf{b}
=(v+v_0)\mathbf{a}=\mathbf{0}$
if and only if $v=v_0$.
The corresponding evaluation is zero on
$\F_{2^s}^\ell\times\{v_0\}$,
while each of the remaining $2^{s-1}-1$
subsets contributes Hamming weight $2^{\ell s-1}$.
When $\mathbf{a}=\mathbf{0}$,
every nonzero evaluation belongs to $L$
and has Hamming weight at least
\(
2^{N-1}>2^{\ell s-1}(2^{s-1}-1).
\)
Therefore,
\(
d_H(C_{D_{s,\ell}})
=2^{\ell s-1}(2^{s-1}-1).
\)

Finally, suppose that
$\Psi(\mathbf{a},\mathbf{b},c)=\mathbf{0}$.
Since every evaluation with
$\mathbf{a}\ne\mathbf{0}$ has positive
Hamming weight by the preceding lower bound,
we must have $\mathbf{a}=\mathbf{0}$.
The injectivity of the evaluation map
defining $L$ then gives
$\mathbf{b}=\mathbf{0}$ and $c=0$.
Thus $\Psi$ is an injective $\F_2$-linear map.
Since its domain has dimension $(2\ell+1)s$
over $\F_2$, we obtain
\(
\dim C_{D_{s,\ell}}=(2\ell+1)s,
\)
completing the proof.
\end{proof}

We next construct a subcode with prescribed
Hamming weights and establish the affine
structure of the generator-matrix columns
required by Theorem~\ref{thm:affine-subcode}.

\begin{lemma}\label{lem:auxiliary-extremal}
There exists an $N$-dimensional subcode
$U\subseteq C_{D_{s,\ell}}$ satisfying
$U+L=C_{D_{s,\ell}}$ and
\[
\wt_H(\mathbf{c})=
\begin{cases}
d, &\text{if }\mathbf{c}\in U\setminus L,\\[4pt]
\displaystyle\frac{n}{2},
&\text{if }\mathbf{c}\in(U\cap L)
\setminus\{\mathbf{0}\}.
\end{cases}
\]
\end{lemma}

\begin{proof}
Fix $v_0\in\mathcal A$ and consider the subcode
\(
U=\{\Psi(\mathbf{a},v_0\mathbf{a},c):
\mathbf{a}\in\F_{2^s}^\ell,\ c\in\F_{2^s},\
\Tr_1^s(cv_0)=0\}.
\)
Since $v_0\in\mathcal A$, we have
$\Tr_1^s(v_0)=1$, so the linear map
$c\mapsto\Tr_1^s(cv_0)$ is nonzero
and has a kernel of binary dimension $s-1$.
Together with the injectivity of $\Psi$
established in Lemma~\ref{lem:auxiliary-parameters},
this gives $\dim U=\ell s+s-1=N$.
For any $\Psi(\mathbf{a},\mathbf{b},c)
\in C_{D_{s,\ell}}$, we have
\(
\Psi(\mathbf{a},\mathbf{b},c)
=\Psi(\mathbf{a},v_0\mathbf{a},0)
+\Psi(\mathbf{0},\mathbf{b}+v_0\mathbf{a},c).
\)
Since $\Psi(\mathbf{a},v_0\mathbf{a},0)\in U$
and $\Psi(\mathbf{0},\mathbf{b}+v_0\mathbf{a},c)
\in L$, we obtain $U+L=C_{D_{s,\ell}}$.
By the injectivity of $\Psi$, a codeword
$\Psi(\mathbf{a},v_0\mathbf{a},c)\in U$
belongs to $L$ if and only if
$\mathbf{a}=\mathbf{0}$.
Thus, for every codeword in $U\setminus L$,
we have $\mathbf{a}\ne\mathbf{0}$.
Since $\Tr_1^s(cv_0)=0$, the corresponding
evaluation equals zero when $v=v_0$, whereas
$(v+v_0)\mathbf{a}\ne\mathbf{0}$
for every $v\in\mathcal A\setminus\{v_0\}$.
Consequently, the remaining $2^{s-1}-1$
subsets each contribute Hamming weight
$2^{\ell s-1}$.
Hence every codeword in $U\setminus L$
has Hamming weight
\(
2^{\ell s-1}(2^{s-1}-1)=d.
\)
On the other hand, every nonzero codeword
in $U\cap L$ has the form
$\Psi(\mathbf{0},\mathbf{0},c)$,
where $\Tr_1^s(cv_0)=0$.
Such a codeword has zero coordinates at all
positions indexed by
$\F_{2^s}^\ell\times\{v_0\}$
and hence cannot be the all-one vector.
Since $L$ is permutation-equivalent to
$\RM(1,N)$, every nonzero codeword in
$U\cap L$ has Hamming weight $\frac{n}{2}$.
\end{proof}

\begin{lemma}\label{lem:auxiliary-affine-columns}
The columns of any full-rank generator matrix
of $C_{D_{s,\ell}}$ are pairwise distinct,
and the column set contains an
$\ell s$-dimensional affine subspace
of $\F_2^{(2\ell+1)s}$.
\end{lemma}

\begin{proof}
Let $G$ be a full-rank generator matrix of
$C_{D_{s,\ell}}$, and denote its column indexed
by $(\mathbf{u},v)\in\Omega$ by
$\mathbf{g}(\mathbf{u},v)$.
By the proof of Lemma~\ref{lem:auxiliary-parameters},
$\Omega$ is affinely isomorphic to $\F_2^N$,
and $L$ consists of the evaluations of all affine
Boolean functions on $\Omega$.
For any two distinct points $(\mathbf{u},v)$ and
$(\mathbf{u}',v')$ in $\Omega$, let
$\mathbf{x}=(x_1,\ldots,x_N)$ and
$\mathbf{y}=(y_1,\ldots,y_N)$ be their corresponding
points in $\F_2^N$ under the affine isomorphism.
Since $\mathbf{x}\ne\mathbf{y}$, there exists
an index $j$ such that $x_j\ne y_j$.
Define an affine Boolean function
$g:\F_2^N\to\F_2$ by $g(\mathbf{z})=z_j$
for $\mathbf{z}=(z_1,\ldots,z_N)\in\F_2^N$.
Then
\(
g(\mathbf{x})=x_j\ne y_j=g(\mathbf{y}).
\)
Thus any two distinct coordinate positions can be
distinguished by a codeword of $L$.
On the other hand, suppose that
$\mathbf{g}(\mathbf{u},v)
=\mathbf{g}(\mathbf{u}',v')$.
For any codeword $\mathbf{c}=\mathbf{w}G
\in C_{D_{s,\ell}}$, we have
\(
\mathbf{w}\mathbf{g}(\mathbf{u},v)
=\mathbf{w}\mathbf{g}(\mathbf{u}',v').
\)
Thus every codeword of $C_{D_{s,\ell}}$ has
equal entries at these two coordinate positions,
contradicting the existence of a codeword in
$L\subseteq C_{D_{s,\ell}}$ with different entries
at these positions.
Therefore, the columns of $G$ are pairwise distinct.

Choose $v_0\in\mathcal A$ and consider
\[
X=\{(\mathbf{u},v_0):
\mathbf{u}\in\F_{2^s}^\ell\}
\subseteq\Omega,
\]
which is an $\ell s$-dimensional affine
subspace over $\F_2$.
For fixed $v=v_0$, each codeword of
$C_{D_{s,\ell}}$ restricts to the evaluation
of the function
\(
\mathbf{u}\longmapsto
\Tr_1^s\bigl((v_0\mathbf{a}+\mathbf{b})
\cdot\mathbf{u}+cv_0\bigr),
\)
which is an affine Boolean function of $\mathbf{u}$.
In particular, the restriction of each row
of $G$ to $X$ is the evaluation of an affine
Boolean function. Consequently, the map
\(
\mathbf{u}\longmapsto\mathbf{g}(\mathbf{u},v_0)
\)
is affine over $\F_2$.
Since the columns of $G$ are pairwise distinct,
this map is injective, and hence its image
\(
\{\mathbf{g}(\mathbf{u},v_0):
\mathbf{u}\in\F_{2^s}^\ell\}
\)
is an $\ell s$-dimensional affine subspace
of $\F_2^{(2\ell+1)s}$ contained in the
column set of $G$.
\end{proof}

Having established the parameters of $C_{D_{s,\ell}}$,
the existence of the required subcodes, and the
affine structure of its generator-matrix columns,
we can now apply Theorem~\ref{thm:affine-subcode}
to determine the complete generalized Hamming
weight hierarchy of $C_{D_{s,\ell}}$.

\begin{theorem}\label{thm:auxiliary-defining-set}
The binary linear code $C_{D_{s,\ell}}$ has parameters
$[n,(2\ell+1)s,d]$, and its complete generalized
Hamming weight hierarchy is given by
\begin{equation}\label{eq:auxiliary-ghw}
d_r(C_{D_{s,\ell}})=
\begin{cases}
(2^r-1)2^{\ell s-r}(2^{s-1}-1),
&\text{if }1\leq r\leq\ell s,\\[4pt]
2d+1-2^{N-r},
&\text{if }\ell s<r\leq N,\\[4pt]
n-2^{(2\ell+1)s-r-1},
&\text{if }N<r<(2\ell+1)s,\\[4pt]
n,
&\text{if }r=(2\ell+1)s.
\end{cases}
\end{equation}
\end{theorem}

\begin{proof}
By Lemma~\ref{lem:auxiliary-parameters},
$C_{D_{s,\ell}}$ has dimension $k=(2\ell+1)s$,
and $L$ is an $[n,N+1,\frac{n}{2}]$ subcode
containing the all-one vector.
Since $n-2d=2^{\ell s}>0$, we have
$d<\frac{n}{2}$.
By Lemma~\ref{lem:auxiliary-affine-columns},
the generator columns of $C_{D_{s,\ell}}$
are pairwise distinct, and the column set
contains an $\ell s$-dimensional affine subspace.
Taking $\rho=\ell s$, we have
\(
A=k-\dim L=\ell s=\rho
\)
and
\(
R=k-\rho-1=(\ell+1)s-1=N.
\)
Since $s\geq 2$ and $\ell\geq 1$, we have
$d_H(L)=\frac{n}{2}$ and
\(
1\leq A=\rho\leq N=\dim L-1.
\)
By Lemma~\ref{lem:auxiliary-extremal},
there exists an $R$-dimensional subcode
$U\subseteq C_{D_{s,\ell}}$ satisfying
$U+L=C_{D_{s,\ell}}$, such that every codeword
in $U\setminus L$ has Hamming weight $d$
and every nonzero codeword in $U\cap L$
has Hamming weight $\frac{n}{2}$.
Thus all the hypotheses of
Theorem~\ref{thm:affine-subcode} are satisfied.

Applying \eqref{eq:unified-ghw} with these
parameters, the second range reduces to
$2d+1-2^{N-r}$, since
$\frac{n-2d}{2^A}=1$ and
$\frac n{2^r}=2^{N-r}$.
The remaining ranges follow by direct
substitution, yielding \eqref{eq:auxiliary-ghw}.
\end{proof}

\begin{example}
Let $s=2$ and $\ell=3$.
By Magma, we obtain that the code $C_{D_{2,3}}$
has parameters $[128,14,32]$ and its complete
generalized Hamming weight hierarchy is
\[
\mathcal H(C_{D_{2,3}})
=(32,48,56,60,62,63,64,96,112,120,124,126,127,128),
\]
which agrees with Theorem~\ref{thm:auxiliary-defining-set}.
\end{example}

\section{Weight Hierarchies of Several Families of
Punctured Codes and Quadratic Extensions of
Reed--Muller Codes}
\label{sec:punctured-applications}

In this section, we determine the complete generalized
Hamming weight hierarchies of three families of
punctured binary linear codes with trace-one position
sets and a family of quadratic extensions of
first-order Reed--Muller codes.
For the first two families of punctured codes,
we establish their permutation equivalences with
suitable members of the defining-set code family
constructed in Section~\ref{sec:affine-subcode}.
For the family of punctured codes arising from
relative trace functions studied in~\cite{Wang2021}
and the quadratic extensions of first-order
Reed--Muller codes, we determine their weight
hierarchies by combining quadratic form techniques
with the affine-subcode criterion.

\subsection{Two Families of Punctured Codes}

In this subsection, we consider two families of punctured
binary linear codes constructed by Wang, Zheng, and
Ding in~\cite{Wang2021}, with the underlying functions
$f(x)=x^{2^s+1}$ and $f(x)=x^{t_1}+x^{t_2}$, respectively.
We establish their permutation equivalences with
$C_{\mathcal D_{s,1}}$ and $C_{\mathcal D_{s,2}}$,
respectively, which enable us to determine their
complete weight hierarchies.

\begin{theorem}\label{thm:norm}
Let $s\geq 2$, let $f:\F_{2^{2s}}\to\F_{2^{2s}}$
be defined by $f(x)=x^{2^s+1}$, and put
$D=\{x\in\F_{2^{2s}}^*:\Tr_1^{2s}(x)=1\}$.
Then $C(f)^{\overline D}$ is permutation-equivalent
to $C_{D_{s,1}}$ and has parameters
$[2^{2s-1},3s,2^{s-1}(2^{s-1}-1)]$.
Its complete generalized Hamming weight
hierarchy is given by
\begin{equation}
d_r(C(f)^{\overline D})=
\begin{cases}
(2^r-1)2^{s-r}(2^{s-1}-1),
&\text{if }1\leq r\leq s,\\[4pt]
2^s(2^{s-1}-1)+1-2^{2s-1-r},
&\text{if }s<r\leq 2s-1,\\[4pt]
2^{2s-1}-2^{3s-r-1},
&\text{if }2s-1<r<3s,\\[4pt]
2^{2s-1},
&\text{if }r=3s.
\end{cases}
\end{equation}
\end{theorem}

\begin{proof}
Since the relative trace
$\Tr_s^{2s}:\F_{2^{2s}}\to\F_{2^s}$
is surjective, we may choose
$\omega\in\F_{2^{2s}}$ such that
$\omega+\omega^{2^s}=1$.
This identity implies that
$\omega\notin\F_{2^s}$, and hence
$\{1,\omega\}$ is an $\F_{2^s}$-basis
of $\F_{2^{2s}}$.
Every $x\in\F_{2^{2s}}$ therefore
has a unique representation $x=u+v\omega$,
where $u,v\in\F_{2^s}$.
It follows that
\(
\Tr_s^{2s}(x)=x+x^{2^s}
=v(\omega+\omega^{2^s})=v.
\)
By the transitivity of the trace, we have
$\Tr_1^{2s}(x)=\Tr_1^s(v)$.
Thus the correspondence $x=u+v\omega\mapsto(u,v)$
gives a bijection between $D$ and
$\F_{2^s}\times\mathcal A$, where
$\mathcal A=\{v\in\F_{2^s}:\Tr_1^s(v)=1\}$.
Since $\omega^{2^s+1}$ is the relative
norm of $\omega$, it belongs to $\F_{2^s}$.
Put $\eta=\omega^{2^s+1}$. Then
\(
x^{2^s+1}
=(u+v\omega)(u+v\omega^{2^s})
=u^2+uv+\eta v^2.
\)
For $a,b\in\F_{2^{2s}}$, put
$\alpha=\Tr_s^{2s}(a)$,
$\beta=\Tr_s^{2s}(b)$, and
$\gamma=\Tr_s^{2s}(b\omega)$.
By the preceding expression for $x^{2^s+1}$
and the transitivity of the trace, we have
\[
\Tr_1^{2s}(ax^{2^s+1}+bx)
=\Tr_1^s\bigl(
\alpha(u^2+uv+\eta v^2)
+\beta u+\gamma v\bigr).
\]
By the surjectivity of $\Tr_s^{2s}$,
$\alpha$ ranges over $\F_{2^s}$ as $a$ varies.
Consider the $\F_{2^s}$-linear map
$b\mapsto(\beta,\gamma)$ from
$\F_{2^{2s}}$ to $\F_{2^s}^2$.
If $\beta=\gamma=0$, then for every
$x=u+v\omega\in\F_{2^{2s}}$, we have
\(
\Tr_s^{2s}(bx)=u\beta+v\gamma=0.
\)
By the nondegeneracy of the relative
trace pairing, we obtain $b=0$.
Thus the map is injective.
Since both spaces have dimension two
over $\F_{2^s}$, this map is an isomorphism,
and hence $(\beta,\gamma)$ ranges over
$\F_{2^s}^2$ as $b$ varies.
Since $a$ and $b$ can be chosen independently,
$\alpha$, $\beta$, and $\gamma$ range
independently over $\F_{2^s}$.

For any $\lambda,z\in\F_{2^s}$, we have
\(
\Tr_1^s(\lambda z^2)
=\Tr_1^s(\lambda^{2^{s-1}}z).
\)
Using this identity, we obtain
\[
\Tr_1^s\bigl(
\alpha(u^2+uv+\eta v^2)+\beta u+\gamma v
\bigr)
=\Tr_1^s(\alpha uv+\beta'u+\gamma'v),
\]
where
$\beta'=\beta+\alpha^{2^{s-1}}$ and
$\gamma'=\gamma+(\alpha\eta)^{2^{s-1}}$.
For each fixed $\alpha$, the map
$(\beta,\gamma)\mapsto(\beta',\gamma')$
is bijective.
Consequently, $\alpha$, $\beta'$, and $\gamma'$
range independently over $\F_{2^s}$.
After reindexing the coordinates of
$C(f)^{\overline D}$ by the elements of
$\F_{2^s}\times\mathcal A$, we obtain the code
\[
\left\{
\bigl(\Tr_1^s(\alpha uv+\beta'u+\gamma'v)
\bigr)_{(u,v)\in\F_{2^s}\times\mathcal A}:
\alpha,\beta',\gamma'\in\F_{2^s}
\right\},
\]
which is precisely $C_{D_{s,1}}$.
Therefore, $C(f)^{\overline D}$ is
permutation-equivalent to $C_{D_{s,1}}$.
The claimed parameters and complete generalized
Hamming weight hierarchy follow from
Theorem~\ref{thm:auxiliary-defining-set}.
\end{proof}

\begin{example}
Let $s=2$.
By Magma, we obtain that the code $C(f)^{\overline D}$
has parameters $[8,6,2]$ and its complete generalized
Hamming weight hierarchy is
\[
\mathcal H(C(f)^{\overline D})
=(2,3,4,6,7,8),
\]
which agrees with Theorem~\ref{thm:norm}.
\end{example}

\begin{theorem}\label{thm:cubic}
Let $s\geq 3$ and put
$D=\{x\in\F_{2^{3s}}^*:\Tr_1^{3s}(x)=1\}$.
Choose two distinct integers
$t_1,t_2\in\{2^s+1,2^{2s}+1,2^{2s}+2^s\}$
and define $f:\F_{2^{3s}}\to\F_{2^{3s}}$
by $f(x)=x^{t_1}+x^{t_2}$.
Then $C(f)^{\overline D}$ is permutation-equivalent
to $C_{D_{s,2}}$ and has parameters
$[2^{3s-1},5s,2^{2s-1}(2^{s-1}-1)]$.
Its complete generalized Hamming weight
hierarchy is given by
\begin{equation}\label{eq:cubic-ghw}
d_r(C(f)^{\overline D})=
\begin{cases}
(2^r-1)2^{2s-r}(2^{s-1}-1),
&\text{if }1\leq r\leq 2s,\\[4pt]
2^{2s}(2^{s-1}-1)+1-2^{3s-1-r},
&\text{if }2s<r\leq 3s-1,\\[4pt]
2^{3s-1}-2^{5s-r-1},
&\text{if }3s-1<r<5s,\\[4pt]
2^{3s-1},
&\text{if }r=5s.
\end{cases}
\end{equation}
\end{theorem}

\begin{proof}
Put $q=2^s$. We first show that the three punctured
codes corresponding to the three choices of
$\{t_1,t_2\}$ are pairwise permutation-equivalent.
The Frobenius map $x\mapsto x^q$ permutes $D$, since
$\Tr_1^{3s}(x^q)=\Tr_1^{3s}(x)$.
Moreover, since $x^{q^3}=x$ for every
$x\in\F_{q^3}$, we have
\(
(x^q)^{q+1}=x^{q^2+q},\,
(x^q)^{q^2+q}=x^{q^2+1},\,
(x^q)^{q^2+1}=x^{q+1}.
\)
Thus the substitution $x\mapsto x^q$
cyclically permutes the three monomials.
For any $a,b\in\F_{q^3}$, we have
\(
\Tr_1^{3s}(af(x^q)+bx^q)
=\Tr_1^{3s}(af(x^q)+b^{q^2}x).
\)
Since $b\mapsto b^{q^2}$ is a bijection on
$\F_{q^3}$, the coordinate permutation induced
by $x\mapsto x^q$ transforms $C(f)^{\overline D}$
into the punctured code associated with the
function $f(x^q)$ and the same position set $D$.
Consequently, the three punctured codes with
position set $D$ arising from the functions
\(
x^{q+1}+x^{q^2+1},\,
x^{q+1}+x^{q^2+q},\,
x^{q^2+1}+x^{q^2+q}
\)
are pairwise permutation-equivalent.
It therefore suffices to consider
\(
f(x)=x^{q^2+1}+x^{q^2+q}
=x^{q^2}(x+x^q).
\)

Put $W=\ker(\Tr_s^{3s})$.
For each $x\in\F_{q^3}$, let
$w=x+x^q$ and $z=\Tr_s^{3s}(x)$.
Since $\Tr_s^{3s}:\F_{q^3}\to\F_q$
is surjective, we have
$\dim_{\F_q}W=2$.
By the Frobenius invariance of the trace,
\(
\Tr_s^{3s}(w)
=\Tr_s^{3s}(x)+\Tr_s^{3s}(x^q)=0,
\)
and hence $w\in W$.
Moreover, we have
\(
z=x+x^q+x^{q^2}=w+x^{q^2},
\)
which gives $x=(w+z)^q$.
Thus the $\F_q$-linear map
$x\mapsto(w,z)$ from $\F_{q^3}$
to $W\times\F_q$ is injective.
Since both spaces have dimension three
over $\F_q$, this map is bijective.
By the transitivity of the trace,
$\Tr_1^{3s}(x)=\Tr_1^s(z)$.
Consequently, the map gives a bijection
between $D$ and $W\times\mathcal A$, where
$\mathcal A=\{z\in\F_q:\Tr_1^s(z)=1\}$.
Under this coordinate change, we have
\(
f(x)=x^{q^2}(x+x^q)
=(z+w)w=zw+w^2.
\)
Thus, after reindexing the coordinates
by the elements of $W\times\mathcal A$,
the codewords of $C(f)^{\overline D}$
take the form
\[
\bigl(
\Tr_1^{3s}(azw+aw^2+b(w+z)^q)
\bigr)_{(w,z)\in W\times\mathcal A},
\]
where $a,b\in\F_{q^3}$.

We first consider the mixed term
$\Tr_1^{3s}(azw)$.
Choose an $\F_q$-basis $\{e_1,e_2\}$ of $W$.
Every $w\in W$ has a unique representation
$w=u_1e_1+u_2e_2$, where $u_1,u_2\in\F_q$.
By the transitivity of the trace, we have
\[
\Tr_1^{3s}(azw)
=\Tr_1^s\bigl(z\Tr_s^{3s}(aw)\bigr)
=\Tr_1^s(\alpha_1u_1z+\alpha_2u_2z),
\]
where $\alpha_i=\Tr_s^{3s}(ae_i)$
for $i=1,2$.
Consider the $\F_q$-linear map
$\Phi:\F_{q^3}\to\F_q^2$ defined by
\(
\Phi(a)=
\bigl(\Tr_s^{3s}(ae_1),
\Tr_s^{3s}(ae_2)\bigr).
\)
By the definition of $\Phi$, we have
\(
\ker\Phi
=\{a\in\F_{q^3}:\Tr_s^{3s}(aw)=0
\text{ for all }w\in W\}.
\)
By the nondegeneracy of the relative
trace pairing, we obtain
\(
\dim_{\F_q}\ker\Phi
=3-\dim_{\F_q}W=1.
\)
For any $a\in\F_q$ and $w\in W$, we have
\(
\Tr_s^{3s}(aw)=a\Tr_s^{3s}(w)=0.
\)
Thus $\F_q\subseteq\ker\Phi$, and hence
$\ker\Phi=\F_q$.
Consequently,
\(
\dim_{\F_q}\operatorname{Im}\Phi
=3-\dim_{\F_q}\ker\Phi=2.
\)
Therefore, $\Phi$ is surjective, and
$(\alpha_1,\alpha_2)$ ranges over $\F_q^2$
as $a$ varies over $\F_{q^3}$.
We next consider the remaining terms.
For each fixed $a\in\F_{q^3}$, the function
$x\mapsto\Tr_1^{3s}(aw^2)$ is $\F_2$-linear,
since $w=x+x^q$.
By the nondegeneracy of the absolute
trace pairing, there exists $b_a\in\F_{q^3}$
such that, for every $x\in\F_{q^3}$,
\(
\Tr_1^{3s}(aw^2)=\Tr_1^{3s}(b_a x).
\)
Consequently,
\(
\Tr_1^{3s}(aw^2+bx)
=\Tr_1^{3s}((b_a+b)x).
\)
For each fixed $a$, as $b$ ranges over
$\F_{q^3}$, so does $b_a+b$.
Thus the above expression ranges over
all $\F_2$-linear maps from $\F_{q^3}$
to $\F_2$.
Since the correspondence
$x\mapsto(u_1,u_2,z)$ is an $\F_q$-linear
isomorphism from $\F_{q^3}$ onto $\F_q^3$,
these linear maps can be expressed as
\(
\Tr_1^s(\beta_1u_1+\beta_2u_2+cz),
\)
where $\beta_1,\beta_2,c$ range
independently over $\F_q$.

Writing $\mathbf{u}=(u_1,u_2)$,
and combining the preceding expressions,
we obtain the code
\[
\left\{
\left(
\Tr_1^s\left(
\sum_{i=1}^{2}(z\alpha_i+\beta_i)u_i+cz
\right)
\right)_{(\mathbf{u},z)\in\F_q^2\times\mathcal A}:
\alpha_1,\alpha_2,\beta_1,\beta_2,c\in\F_q
\right\}.
\]
Since $(\alpha_1,\alpha_2)$ ranges over
$\F_q^2$ as $a$ varies, and
$\beta_1,\beta_2,c$ can be chosen arbitrarily
for each fixed $a$, all five coefficients
range independently over $\F_q$.
The above code is precisely $C_{D_{s,2}}$.
Therefore, $C(f)^{\overline D}$ is
permutation-equivalent to $C_{D_{s,2}}$.
The claimed parameters and complete generalized
Hamming weight hierarchy follow from
Theorem~\ref{thm:auxiliary-defining-set}.
\end{proof}

\begin{example}
Let $s=3$ and $f(x)=x^{65}+x^{72}$.
By Magma, we obtain that the punctured code
$C(f)^{\overline D}$ has parameters $[256,15,96]$
and its complete generalized Hamming weight
hierarchy is
\[
\mathcal H(C(f)^{\overline D})
=(96,144,168,180,186,189,191,192,224,240,248,252,254,255,256),
\]
which agrees with Theorem~\ref{thm:cubic}.
\end{example}

\subsection{Punctured Codes from Relative-Trace Functions}

In this subsection, we determine the complete
generalized Hamming weight hierarchies of the
punctured codes associated with the quadratic
trace functions considered in
\cite[Theorem~21]{Wang2021}.
By expressing these functions in a quadratic
normal form adapted to the trace-one
coordinate set, we can apply
Theorem~\ref{thm:affine-subcode}.

Let $m\geq 4$, $s\mid m$, and
$e=\frac{m}{s}\geq 3$, with $(m,s)\ne(4,1)$.
Put $q=2^s$ and $n=2^{m-1}$.
Define the function $f:\F_{2^m}\to\F_{2^m}$ by
$f(x)=\Tr_s^m(x^{q+1})$, and let the position set be
$D=\{x\in\F_{2^m}^*:\Tr_1^m(x)=1\}$.

Let
\[
L=C_D=\left\{
\bigl(\Tr_1^m(bx)\bigr)_{x\in D}:
b\in\F_{2^m}
\right\}.
\]
By setting $a=0$ in~\eqref{eq:punctured-code},
we obtain $L\subseteq C(f)^{\overline D}$.
By Lemma~\ref{lem:trace-one-RM} and its proof,
$L$ consists of the evaluations of
all binary affine functions on $D$
and is permutation-equivalent to
$\RM(1,m-1)$. In particular,
$\dim L=m$, $d_H(L)=\frac n2$,
and $L$ contains the all-one vector.

Note that $f$ takes values in $\F_q$ and is
a quadratic form over $\F_q$.
For convenience, we denote this quadratic form
by $Q$.
For any $x,y\in\F_{2^m}$, the polar form of $Q$
is given by
\[
B(x,y)=Q(x+y)-Q(x)-Q(y)
=\Tr_s^m(x^qy+xy^q).
\]
By the Frobenius invariance of the trace, we have
\(
B(x,y)=\Tr_s^m((x^q+x^{q^{e-1}})y).
\)
By the nondegeneracy of the relative trace pairing,
$x\in\operatorname{Rad}(B)$ if and only if
$x^q+x^{q^{e-1}}=0$, or equivalently, $x^{q^2}=x$.
Consequently,
$\operatorname{Rad}(B)=\F_{q^{\gcd(e,2)}}$.
Put $b_0=\dim_{\F_q}\operatorname{Rad}(B)=\gcd(e,2)$
and $h=\frac{e-b_0}{2}$.

The following lemma establishes a coordinate
representation of $C(f)^{\overline D}$ by choosing
a suitable basis of $\F_{2^m}$ over $\F_q$
adapted to both the polar form $B$ and
the position set $D$.

\begin{lemma}\label{lem:relative-normal-form}
There exists an $\F_q$-linear isomorphism
$\Phi:\F_{2^m}\to\F_q^{2h+b_0}$ given by
\[
\Phi(x)=(u_1,v_1,\ldots,u_h,v_h,z_1,\ldots,z_{b_0}),
\]
where $z_1,\ldots,z_{b_0}$ are the coordinates
corresponding to an $\F_q$-basis of
$\operatorname{Rad}(B)$.
Under this isomorphism, the position set $D$
is described by
\[
\begin{cases}
\Tr_1^s(z_1)=1,
&\text{if }e\text{ is odd or }e\equiv2\pmod4,\\[4pt]
\Tr_1^s(v_1)=1,
&\text{if }e\equiv0\pmod4,
\end{cases}
\]
with all remaining coordinates unrestricted.
In these coordinates, let $\alpha$ and $\varphi$
range independently over $\F_q$ and all binary
affine functions on $D$, respectively.
Then $C(f)^{\overline D}$ is permutation-equivalent
to the code obtained by evaluating the functions
\(
\Tr_1^s\left(\alpha\sum_{i=1}^h u_iv_i\right)
+\varphi
\)
on $D$.
\end{lemma}

\begin{proof}
Since $\operatorname{Rad}(B)=\F_{q^{\gcd(e,2)}}$,
we have $\operatorname{Rad}(B)=\F_q$ if $e$ is odd
and $\operatorname{Rad}(B)=\F_{q^2}$ if $e$ is even.
For any $t\in\operatorname{Rad}(B)$, by the definition
of the relative trace, we have
\[
\Tr_s^m(t)=
\sum_{i=0}^{e-1}t^{q^i}
=
\begin{cases}
t, &\text{if }e\text{ is odd},\\
t+t^q, &\text{if }e\equiv2\pmod4,\\
0, &\text{if }e\equiv0\pmod4.
\end{cases}
\]
Let $\overline B$ be the alternating bilinear form
induced by $B$ on the quotient space
$\F_{2^m}/\operatorname{Rad}(B)$.
Since $\overline B$ is nondegenerate and
$\dim_{\F_q}(\F_{2^m}/\operatorname{Rad}(B))=2h$,
this quotient space admits a symplectic basis
$\{\overline e_1,\overline f_1,\ldots,
\overline e_h,\overline f_h\}$ satisfying,
for all $1\leq i,j\leq h$,
\(
\overline B(\overline e_i,\overline f_j)
=\delta_{ij},\,
\overline B(\overline e_i,\overline e_j)
=\overline B(\overline f_i,\overline f_j)=0.
\)

We now choose a suitable symplectic basis
and its representatives in $\F_{2^m}$
according to the restriction of $\Tr_s^m$
to $\operatorname{Rad}(B)$.
When $e$ is odd or $e\equiv2\pmod4$,
the restriction of $\Tr_s^m$ to
$\operatorname{Rad}(B)$ is nonzero.
Hence we may choose an $\F_q$-basis
$\{r_1,\ldots,r_{b_0}\}$ of $\operatorname{Rad}(B)$
such that $\Tr_s^m(r_1)=1$ and
$\Tr_s^m(r_j)=0$ for all $2\leq j\leq b_0$.
Choose a symplectic basis of
$\F_{2^m}/\operatorname{Rad}(B)$ as above,
and let $e_i,f_i\in\F_{2^m}$ be representatives
of $\overline e_i,\overline f_i$, respectively.
For each representative $t$, replace $t$ by
$t+\Tr_s^m(t)r_1$.
Since $r_1\in\operatorname{Rad}(B)$,
this replacement preserves the corresponding
coset and all symplectic pairings.
Moreover,
\(
\Tr_s^m(t+\Tr_s^m(t)r_1)
=\Tr_s^m(t)+\Tr_s^m(t)\Tr_s^m(r_1)=0.
\)
Thus the adjusted representatives satisfy
\(
\Tr_s^m(e_1)=\Tr_s^m(f_1)=\cdots
=\Tr_s^m(e_h)=\Tr_s^m(f_h)=0.
\)
When $e\equiv0\pmod4$, we have
$\Tr_s^m(t)=0$ for every
$t\in\operatorname{Rad}(B)$.
Since $\Tr_s^m$ is surjective, it induces
a nonzero $\F_q$-linear map from
$\F_{2^m}/\operatorname{Rad}(B)$ to $\F_q$.
By the nondegeneracy of $\overline B$,
there exists a unique nonzero element
$\overline e_1\in\F_{2^m}/\operatorname{Rad}(B)$
such that, for every $x\in\F_{2^m}$,
\(
\Tr_s^m(x)
=\overline B(\overline e_1,
x+\operatorname{Rad}(B)).
\)
Choose $\overline f_1$ satisfying
$\overline B(\overline e_1,\overline f_1)=1$
and extend this pair to a symplectic basis
$\{\overline e_1,\overline f_1,\ldots,
\overline e_h,\overline f_h\}$ of
$\F_{2^m}/\operatorname{Rad}(B)$.
Choose representatives $e_i,f_i\in\F_{2^m}$
of these basis vectors and an arbitrary
$\F_q$-basis $\{r_1,\ldots,r_{b_0}\}$
of $\operatorname{Rad}(B)$.
By the defining property of $\overline e_1$
and the symplectic pairings, we have
$\Tr_s^m(f_1)=1$, $\Tr_s^m(e_i)=0$
for all $1\leq i\leq h$, and
$\Tr_s^m(f_i)=0$ for all $2\leq i\leq h$.

In either case, the representatives
$e_1,f_1,\ldots,e_h,f_h$, together with
$r_1,\ldots,r_{b_0}$, form an $\F_q$-basis
of $\F_{2^m}$.
For any $x\in\F_{2^m}$, there exist unique
coefficients $u_i,v_i,z_j\in\F_q$ such that
\[
x=\sum_{i=1}^h(u_ie_i+v_if_i)
+\sum_{j=1}^{b_0}z_jr_j.
\]
Define the $\F_q$-linear isomorphism
$\Phi:\F_{2^m}\to\F_q^{2h+b_0}$ by
\(
\Phi(x)=(u_1,v_1,\ldots,u_h,v_h,z_1,\ldots,z_{b_0}).
\)
By the linearity of the relative trace, we have
\[
\Tr_s^m(x)
=\sum_{i=1}^h
\bigl(u_i\Tr_s^m(e_i)+v_i\Tr_s^m(f_i)\bigr)
+\sum_{j=1}^{b_0}z_j\Tr_s^m(r_j).
\]
By the choice of the basis vectors in the two cases,
we obtain
\[
\Tr_s^m(x)=
\begin{cases}
z_1, &\text{if }e\text{ is odd or }e\equiv2\pmod4,\\
v_1, &\text{if }e\equiv0\pmod4.
\end{cases}
\]
By the transitivity of the trace,
$\Tr_1^m(x)=\Tr_1^s(\Tr_s^m(x))$.
Hence the position condition $\Tr_1^m(x)=1$
is equivalent to $\Tr_1^s(z_1)=1$ when $e$
is odd or $e\equiv2\pmod4$, and to
$\Tr_1^s(v_1)=1$ when $e\equiv0\pmod4$,
with all remaining coordinates unrestricted.

It remains to establish the permutation equivalence.
In the new coordinates, put
$Q_0(x)=\sum_{i=1}^h u_iv_i$.
By the symplectic pairings of the chosen basis
and the fact that $r_1,\ldots,r_{b_0}$ belong
to $\operatorname{Rad}(B)$,
the quadratic forms $Q$ and $Q_0$ have
the same polar form.
Consequently, for any $x,y\in\F_{2^m}$,
\(
(Q-Q_0)(x+y)=(Q-Q_0)(x)+(Q-Q_0)(y).
\)
Thus, for each fixed $\alpha\in\F_q$,
the map
$x\mapsto\Tr_1^s(\alpha(Q(x)-Q_0(x)))$
is $\F_2$-linear.
For any $a,b\in\F_{2^m}$, put
$\alpha=\Tr_s^m(a)$.
Since $Q(x)\in\F_q$, by the transitivity
of the trace, we have
\[
\Tr_1^m(aQ(x)+bx)
=\Tr_1^s(\alpha Q(x))+\Tr_1^m(bx)
=\Tr_1^s(\alpha Q_0(x))
+\Tr_1^s(\alpha(Q(x)-Q_0(x)))
+\Tr_1^m(bx).
\]
By the proof of Lemma~\ref{lem:trace-one-RM},
as $b$ ranges over $\F_{2^m}$, the restrictions
of $x\mapsto\Tr_1^m(bx)$ to $D$ give all
binary affine functions on $D$.
For each fixed $\alpha$, the second term
on the right-hand side is a fixed binary
linear function. Hence the sum of the last
two terms also ranges over all binary affine
functions on $D$.
Moreover, by the surjectivity of $\Tr_s^m$,
$\alpha$ ranges over $\F_q$ as $a$ varies.
Therefore, after reindexing the coordinates
under $\Phi$, we obtain the code
consisting of the evaluations of
\(
\Tr_1^s\left(\alpha\sum_{i=1}^h u_iv_i\right)
+\varphi
\)
on $D$ in the new coordinates, where
$\alpha$ and $\varphi$ range independently
over $\F_q$ and all binary affine functions
on $D$, respectively.
This establishes the claimed permutation equivalence.
\end{proof}

With the notation of Lemma~\ref{lem:relative-normal-form},
define
\[
\rho=
\begin{cases}
s(h+b_0)-1,
&\text{if }e\text{ is odd or }e\equiv2\pmod4,\\
s(h+b_0),
&\text{if }e\equiv0\pmod4.
\end{cases}
\]
Further set $d=\frac{n-2^\rho}{2}$ and
$R=m+s-\rho-1$, where
\[
R=
\begin{cases}
s(h+1),
&\text{if }e\text{ is odd or }e\equiv2\pmod4,\\
s(h+1)-1,
&\text{if }e\equiv0\pmod4.
\end{cases}
\]
The following lemma establishes
the properties needed to apply
Theorem~\ref{thm:affine-subcode}.

\begin{lemma}\label{lem:relative-extremal}
The punctured code $C(f)^{\overline D}$ has
parameters $[n,m+s,d]$.
There exists an $R$-dimensional subcode
$U\subseteq C(f)^{\overline D}$ such that
$U+L=C(f)^{\overline D}$ with $L=C_D$, and
\[
\wt_H(c)=
\begin{cases}
d, &\text{if }c\in U\setminus L,\\[4pt]
\displaystyle\frac{n}{2},
&\text{if }c\in(U\cap L)\setminus\{\mathbf{0}\}.
\end{cases}
\]
Moreover, the column set of any full-rank
generator matrix of $C(f)^{\overline D}$
contains a $\rho$-dimensional affine subspace.
\end{lemma}

\begin{proof}
By Lemma~\ref{lem:relative-normal-form},
after reindexing the coordinates under $\Phi$,
every codeword $c\in C(f)^{\overline D}$
can be written as $c=(c_x)_{x\in D}$ with
\(
c_x=\Tr_1^s(\alpha Q_0(x))+\varphi(x),
\)
where $Q_0(x)=\sum_{i=1}^h u_iv_i$, and
$\alpha$ and $\varphi$ range independently
over $\F_q$ and all binary affine functions
on $D$, respectively.
Recall that
\(
\wt_H(c)=\frac{n-S(c)}{2},
\)
where $S(c)=\sum_{x\in D}(-1)^{c_x}$.
When $\alpha=0$, the corresponding
codeword belongs to $L$, whose
nonzero codewords have Hamming
weight at least $\frac{n}{2}$ by
Lemma~\ref{lem:trace-one-RM}.
We therefore first establish
a weight bound for codewords
with $\alpha\ne0$.
Since every binary affine function on $D$
is the restriction of an $\F_2$-linear map
from $\F_{2^m}$ to $\F_2$, there exist
coefficients $\beta_i,\gamma_i,\delta_j\in\F_q$
such that
\[
\varphi(x)=\Tr_1^s\left(
\sum_{i=1}^h(\beta_i u_i+\gamma_i v_i)
+\sum_{j=1}^{b_0}\delta_jz_j
\right).
\]
For each unrestricted coordinate pair $(u_i,v_i)$,
the corresponding factor in the character sum is
\(
\sum_{u,v\in\F_q}
\chi(\alpha uv+\beta_i u+\gamma_i v).
\)
For $\alpha\in\F_q^*$ and $\beta,\gamma\in\F_q$,
summing first over $u$ and applying the
orthogonality relation~\eqref{eq:character-orthogonality}
gives
\begin{equation}\label{eq:pair-sum-relative}
\sum_{u,v\in\F_q}
\chi(\alpha uv+\beta u+\gamma v)
=q\chi\left(\frac{\beta\gamma}{\alpha}\right).
\end{equation}
Indeed, the inner sum over $u$
is zero unless $\alpha v+\beta=0$,
which has a unique solution in
$\F_q$; in that case, the inner
sum equals $q$. Thus each
unrestricted coordinate pair
contributes a factor of absolute
value $q$.
Let $G$ be a full-rank generator matrix of
$C(f)^{\overline D}$.
Since $L$ consists of the evaluations of all
binary affine functions on $D$, any two
distinct coordinate positions can be distinguished
by a codeword of $L$.
As $L\subseteq C(f)^{\overline D}$,
the columns of $G$ are pairwise distinct. We now distinguish two cases according
to the position condition in
Lemma~\ref{lem:relative-normal-form}.

\par\noindent\textbf{Case 1:} $e$ is odd or
$e\equiv2\pmod4$.
By Lemma~\ref{lem:relative-normal-form},
the position condition is
$\Tr_1^s(z_1)=1$, while all other
coordinates are unrestricted.
For $\alpha\ne0$, applying
\eqref{eq:pair-sum-relative}
to the $h$ unrestricted coordinate
pairs gives a contribution of
absolute value $q^h$.
The remaining factor in the character sum
corresponding to the radical coordinates is
\(
\sum_{\substack{z_1,\ldots,z_{b_0}\in\F_q\\
\Tr_1^s(z_1)=1}}
\chi\left(\sum_{j=1}^{b_0}\delta_jz_j\right).
\)
Since there are $\frac{q^{b_0}}{2}$
admissible radical-coordinate
tuples, the absolute value of this
sum is at most $\frac{q^{b_0}}{2}$.
Consequently,
\(
|S(c)|
\le \frac{q^{h+b_0}}{2}
=2^{s(h+b_0)-1}
=2^\rho.
\)
Since $e=2h+b_0$ and $h\geq1$, we have
$m-1-\rho=sh>0$.
Hence $2^\rho<n$, and every codeword with
$\alpha\ne0$ has Hamming weight at least
$d=\frac{n-2^\rho}{2}>0$.

To attain this bound, we set the
coefficients of $u_i$ in the affine
part to zero, while allowing those
of $v_i$ to vary freely.
By \eqref{eq:pair-sum-relative},
each such coordinate pair then
contributes exactly $q$ to the
character sum when $\alpha\ne0$,
independently of the coefficients
of $v_i$. Accordingly,
let $U\subseteq C(f)^{\overline D}$
consist of the evaluations of the functions
\[
\Tr_1^s\left(
\alpha Q_0+\sum_{i=1}^h\gamma_i v_i
\right)
\]
on $D$ as $\alpha,\gamma_1,\ldots,\gamma_h$
range independently over $\F_q$.
To determine $\dim U$, suppose
that some choice of
$\alpha,\gamma_1,\ldots,\gamma_h$
yields the zero codeword.
If $\alpha\ne0$, the preceding
bound would give
$\wt_H(c)\ge d>0$,
a contradiction. Hence $\alpha=0$.
Since $v_1,\ldots,v_h$ vary
independently over $\F_q$,
the nondegeneracy of the trace
pairing implies
$\gamma_1=\cdots=\gamma_h=0$.
Thus the evaluation map is
injective, and
$\dim U=s(h+1)=R$.
Moreover, every codeword of
$C(f)^{\overline D}$ can be expressed
as the sum of the evaluations of
$\Tr_1^s(\alpha Q_0)$ and $\varphi$.
By the definition of $U$, the
evaluation of $\Tr_1^s(\alpha Q_0)$
belongs to $U$, while that of
$\varphi$ belongs to $L$ by
Lemma~\ref{lem:trace-one-RM}.
Therefore $U+L=C(f)^{\overline D}$.

The preceding positive weight bound
also shows that a codeword of $U$
with $\alpha\ne0$ cannot belong
to $L$. Otherwise, subtracting
its representation as an affine
evaluation would yield a zero
codeword with a nonzero quadratic
coefficient, a contradiction.
Conversely, every codeword of $U$
with $\alpha=0$ belongs to $L$.
Thus $U\setminus L$ consists
precisely of the codewords with
$\alpha\ne0$, while $U\cap L$
consists of those with $\alpha=0$.
For $\alpha\ne0$, the coefficient
$\beta_i$ of $u_i$ in the affine
part of the functions defining $U$
is zero. Hence,
\eqref{eq:pair-sum-relative}
shows that each coordinate pair
$(u_i,v_i)$ contributes exactly
$q$ to the character sum.
Since no radical-coordinate terms
occur in these functions, the
radical coordinates contribute
$\frac{q^{b_0}}{2}$. Consequently,
\(
S(c)=q^h\frac{q^{b_0}}{2}
=2^\rho,
\)
and every codeword in $U\setminus L$
has Hamming weight $d$.
We next determine the weights of
the nonzero codewords in $U\cap L$
and construct the required affine
subspace of generator columns.
Using the coordinates of
Lemma~\ref{lem:relative-normal-form},
consider
\[
X=\{x\in D:
v_1(x)=\cdots=v_h(x)=0\}.
\]
Since $u_1,\ldots,u_h$ and
$z_2,\ldots,z_{b_0}$ vary freely
over $\F_q$, while $z_1$ satisfies
$\Tr_1^s(z_1)=1$, the set $X$
is a binary affine subspace of
dimension $s(h+b_0)-1=\rho$.
Since every codeword of $U\cap L$
corresponds to $\alpha=0$, it is
the evaluation of
$\Tr_1^s(\sum_{i=1}^h\gamma_i v_i)$
and hence is zero at every point of $X$.
Hence no nonzero codeword of
$U\cap L$ is the all-one vector.
By Lemma~\ref{lem:trace-one-RM},
every nonzero codeword of
$U\cap L$ has Hamming weight
$\frac{n}{2}$.
Furthermore, since $Q_0(x)=0$ for every $x\in X$,
the restriction of each row of $G$ to $X$
is the evaluation of a binary affine function.
Consequently, the columns of $G$ indexed by $X$
form an affine subspace.
Since the columns of $G$ are pairwise distinct,
this affine subspace contains exactly
$|X|=2^\rho$ points and hence has dimension $\rho$.

\par\noindent\textbf{Case 2:} $e\equiv0\pmod4$.
By Lemma~\ref{lem:relative-normal-form},
the position condition is
$\Tr_1^s(v_1)=1$, while all other
coordinates are unrestricted.
For a codeword with $\alpha\ne0$, the terms
depending on $u_1$ in the expression of $c_x$
can be written as
$\Tr_1^s((\alpha v_1+\beta_1)u_1)$.
As $u_1$ ranges freely over
$\F_q$, the orthogonality relation~\eqref{eq:character-orthogonality} shows that its character sum
is zero unless
$\alpha v_1+\beta_1=0$,
in which case it equals $q$.
Thus a nonzero contribution is
possible only when
$v_1=\frac{\beta_1}{\alpha}$
satisfies $\Tr_1^s(v_1)=1$.
By \eqref{eq:pair-sum-relative},
the remaining $h-1$ coordinate
pairs $(u_i,v_i)$, $2\le i\le h$,
contribute a factor of absolute
value $q^{h-1}$, while summation
over the radical coordinates
$z_1,z_2$ has absolute value
at most $q^2$. Together with
the factor $q$ from summation
over $u_1$, this yields
\(
|S(c)|
\le q\cdot q^{h-1}\cdot q^2
=q^{h+2}=2^\rho.
\)
Since $e=2h+2$ and $(m,s)\ne(4,1)$,
we have $sh>1$, and hence
$m-1-\rho=sh-1>0$.
Consequently, every codeword with $\alpha\ne0$
has Hamming weight at least
$d=\frac{n-2^\rho}{2}>0$.

To attain this bound, choose
$v_0\in\F_q$ satisfying
$\Tr_1^s(v_0)=1$ and set
$\beta_1=\alpha v_0$ and
$\beta_i=0$ for $i\ge2$.
For $\alpha\ne0$, summation
over $u_1,\ldots,u_h$ then
forces $v_1=v_0$ and
$v_i=0$ for $i\ge2$.
We further impose
$\Tr_1^s(\gamma_1v_0)=0$,
so that the surviving character
value
$\chi(\gamma_1v_0)$ equals $1$.
Accordingly, let $U\subseteq C(f)^{\overline D}$
consist of the evaluations on $D$ of the following
functions, where $\alpha,\gamma_1,\ldots,\gamma_h$
range over $\F_q$ subject to $\Tr_1^s(\gamma_1v_0)=0$:
\[
\Tr_1^s\left(
\alpha(Q_0+v_0u_1)
+\sum_{i=1}^h\gamma_i v_i
\right).
\]
To determine $\dim U$, suppose
that some choice of these
parameters yields the zero codeword.
The preceding positive weight
bound then implies $\alpha=0$.
Since $v_2,\ldots,v_h$ vary
independently over $\F_q$,
the nondegeneracy of the trace
pairing implies $\gamma_i=0$
for $2\le i\le h$.
The zero-evaluation condition
then reduces to
$\Tr_1^s(\gamma_1v_1)=0$
for every $v_1\in\F_q$ satisfying
$\Tr_1^s(v_1)=1$.
By Lemma~\ref{lem:trace-one-set}(ii),
we have $\gamma_1=0$.
Thus the evaluation map is
injective. Since
$\Tr_1^s(\gamma_1v_0)=0$
imposes one nontrivial binary
linear constraint on $\gamma_1$,
we obtain
\(
\dim U=s+s(h-1)+(s-1)
=s(h+1)-1=R.
\)
Moreover, every codeword of
$C(f)^{\overline D}$ can be expressed
as the sum of the evaluations of
$\Tr_1^s(\alpha(Q_0+v_0u_1))$
and $\varphi+\Tr_1^s(\alpha v_0u_1)$.
By the definition of $U$, the
first evaluation belongs to $U$,
while the second belongs to $L$
by Lemma~\ref{lem:trace-one-RM}.
Therefore $U+L=C(f)^{\overline D}$.
For $\alpha\ne0$, summation over
$u_1,\ldots,u_h$ forces
$v_1=v_0$ and $v_i=0$ for
$i\ge2$. Under these conditions,
the remaining affine term is
$\Tr_1^s(\gamma_1v_0)=0$,
so all surviving character
values are $1$. Therefore
\(
S(c)=q^h q^2=2^\rho,
\)
and every codeword of $U$
with $\alpha\ne0$ has weight $d$.
We next determine the weights of
the nonzero codewords in $U\cap L$
and verify the required
affine-subspace condition.
Consider
\[
X=\{x\in D:v_1(x)=v_0,\,
v_i(x)=0\text{ for }i\ge2\}.
\]
Since $u_1,\ldots,u_h$ and
$z_1,z_2$ vary freely over
$\F_q$, the set $X$ is a binary
affine subspace of dimension
$s(h+2)=\rho$. As in Case 1, the preceding
positive weight bound shows that
$U\cap L$ consists precisely of
the codewords with $\alpha=0$.
Every such codeword is the
evaluation of
$\Tr_1^s(\sum_{i=1}^h\gamma_i v_i)$
and hence is zero at every point of $X$, since
$\Tr_1^s(\gamma_1v_0)=0$.
Thus no nonzero codeword of
$U\cap L$ is the all-one vector.
By Lemma~\ref{lem:trace-one-RM},
every nonzero codeword of
$U\cap L$ has Hamming weight
$\frac{n}{2}$. Furthermore, since $Q_0(x)=v_0u_1$ for every
$x\in X$, the restriction of each row of $G$
to $X$ is the evaluation of a binary affine
function.
Consequently, the columns of $G$ indexed by $X$
form an affine subspace.
Since the columns of $G$ are pairwise distinct,
this affine subspace contains exactly
$|X|=2^\rho$ points and hence has dimension $\rho$.

In both cases, we have established
$U+L=C(f)^{\overline D}$, and
$U\cap L$ consists precisely of the evaluations
in $U$ with $\alpha=0$.
Since the evaluation map defining $U$ is injective,
the quotient $U/(U\cap L)$ has dimension $s$
over $\F_2$. Consequently,
\[
\dim C(f)^{\overline D}
=\dim L+\dim(U/(U\cap L))
=m+s.
\]
Moreover, every nonzero codeword in $L$ has
Hamming weight at least $\frac{n}{2}>d$,
and every codeword with $\alpha\ne0$ has
Hamming weight at least $d$.
Since $\dim(U/(U\cap L))=s>0$,
we have $U\setminus L\ne\varnothing$.
As every codeword in $U\setminus L$ has
Hamming weight $d$, we obtain
\(
d_H(C(f)^{\overline D})=d.
\)
Therefore, $C(f)^{\overline D}$ has parameters
$[n,m+s,d]$, completing the proof.
\end{proof}

With the minimum distance, the required
subcode, and the affine structure of the
generator columns established, we now
apply Theorem~\ref{thm:affine-subcode}
to determine the complete generalized
Hamming weight hierarchy of
$C(f)^{\overline D}$.

\begin{theorem}\label{thm:relative-trace}
With the notation and assumptions above,
the complete generalized Hamming weight
hierarchy of $C(f)^{\overline D}$ is given by
\begin{equation}\label{eq:relative-hierarchy}
d_r(C(f)^{\overline D})=
\begin{cases}
\displaystyle\frac{(2^r-1)d}{2^{r-1}},
&\text{if }1\leq r\leq s,\\[6pt]
2d+2^{\rho-s}-2^{m-1-r},
&\text{if }s<r\leq R,\\[6pt]
n-2^{m+s-r-1},
&\text{if }R<r<m+s,\\[4pt]
n,&\text{if }r=m+s.
\end{cases}
\end{equation}
\end{theorem}

\begin{proof}
By the proof of Lemma~\ref{lem:relative-extremal},
the columns of any full-rank generator matrix
of $C(f)^{\overline D}$ are pairwise distinct.
By Lemma~\ref{lem:trace-one-RM}, we have
$\dim L=m$, $d_H(L)=\frac{n}{2}$, and $L$
contains the all-one vector.
By the definitions of $d$ and $\rho$, we have
$d<\frac{n}{2}$ and
\(
1\leq s\leq\rho\leq m-1=\dim L-1.
\)
Together with Lemma~\ref{lem:relative-extremal},
these facts show that all the hypotheses of
Theorem~\ref{thm:affine-subcode} are satisfied
with $k=m+s$, $A=s$, and $R=m+s-\rho-1$.
Substituting these parameters, together with
$n-2d=2^\rho$ and $n=2^{m-1}$,
into~\eqref{eq:unified-ghw}
gives~\eqref{eq:relative-hierarchy}.
\end{proof}

\begin{remark}\label{rem:degenerate-cases}
When $(m,s)=(4,1)$, every $x\in D$ satisfies
$x^{15}=1$ and $x^3\ne1$, since
$\Tr_1^4(x)=0$ for all $x\in\F_4$.
Consequently, $x^3$ has multiplicative order $5$,
and hence
\(
\Tr_1^4(x^3)=x^3+x^6+x^9+x^{12}=1.
\)
Thus $C(f)^{\overline D}=C_D$ is
permutation-equivalent to $\RM(1,3)$,
with parameters $[8,4,4]$ and complete
generalized Hamming weight hierarchy
$(4,6,7,8)$.
When $e=1$, we have $f(x)=x^2$,
which is $\F_2$-linear.
When $e=2$, we have $x^{2^s+1}\in\F_{2^s}$,
and hence $f(x)=\Tr_s^m(x^{2^s+1})=0$.
In both cases, $C(f)^{\overline D}=C_D$
is permutation-equivalent to $\RM(1,m-1)$.
\end{remark}

\begin{example}
Let $(m,s)=(6,2)$. Then $e=3$, $\rho=3$,
and $R=4$.
By Magma, the punctured code $C(f)^{\overline D}$
has parameters $[32,8,12]$.
By~\eqref{eq:relative-hierarchy}, we have
\[
\mathcal H(C(f)^{\overline D})
=(12,18,22,24,28,30,31,32).
\]
\end{example}

\begin{example}
Let $(m,s)=(8,2)$. Then $e=4$, $\rho=6$,
and $R=3$.
By Magma, the punctured code $C(f)^{\overline D}$
has parameters $[128,10,32]$.
By~\eqref{eq:relative-hierarchy}, we have
\[
\mathcal H(C(f)^{\overline D})
=(32,48,64,96,112,120,124,126,127,128).
\]
\end{example}

\subsection{Quadratic Extensions of First-Order Reed--Muller Codes}

The weight distributions of second-order
Reed--Muller codes and related code families
have been studied in~\cite{Li2019}.
Here we consider binary linear codes obtained
by evaluating all sums of binary affine functions
and scalar multiples of a fixed quadratic Boolean
function. Such codes contain $\RM(1,N)$ as a
subcode. We determine their complete generalized
Hamming weight hierarchies in terms of the rank
of the polar form of the quadratic Boolean function.

\begin{theorem}\label{thm:single-quadratic}
Let $Q:\F_2^N\to\F_2$ be a quadratic
Boolean function whose polar form has
rank $2h>0$. Define the binary linear code
\(
C_Q=\left\{
\bigl(\alpha Q(\mathbf{x})+\mathbf{a}\cdot\mathbf{x}
+b\bigr)_{\mathbf{x}\in\F_2^N}:
\alpha,b\in\F_2,\ \mathbf{a}\in\F_2^N
\right\}.
\)
Then $\dim C_Q=N+2$, and its complete
generalized Hamming weight hierarchy is
\[
d_r(C_Q)=
\begin{cases}
2^N-2^{N-r}-2^{N-h-1},
&\text{if }1\leq r\leq h,\\[2mm]
2^N-2^{N-r+1},
&\text{if }h+1\leq r\leq N+1,\\[2mm]
2^N,
&\text{if }r=N+2.
\end{cases}
\]
\end{theorem}

\begin{proof}
To apply Theorem~\ref{thm:affine-subcode},
we take
\(
L=\RM(1,N)=\left\{
(\mathbf{a}\cdot\mathbf{x}+b)_{\mathbf{x}\in\F_2^N}:
\mathbf{a}\in\F_2^N,\ b\in\F_2
\right\}.
\)
By setting $\alpha=0$ in the definition of $C_Q$,
we have $L\subseteq C_Q$.
By the binary normal form following
Lemma~\ref{lem:quadratic-normal-form},
an invertible $\F_2$-linear change
of coordinates allows us to write
\(
Q=\sum_{i=1}^h u_iv_i+\ell_0,
\)
where $\ell_0$ is an affine Boolean
function and
$u_1,v_1,\ldots,u_h,v_h,
z_1,\ldots,z_{N-2h}$
are binary coordinates.
Since $\ell_0$ is an affine Boolean function,
replacing $Q$ by $Q+\ell_0$ in the definition
of $C_Q$ does not change the code.
Moreover, the invertible linear change of
coordinates induces a permutation of the
evaluation positions.
Thus, up to permutation equivalence, we may
assume that $Q=\sum_{i=1}^h u_iv_i$.
Since the polar form of $Q$ has positive rank,
$Q$ is not an affine Boolean function.
Consequently,
\(
(Q(\mathbf{x}))_{\mathbf{x}\in\F_2^N}\notin L.
\)
By the definition of $C_Q$, we obtain
$\dim C_Q=\dim L+1=N+2$.
For every affine Boolean function
$\varphi$, Lemma~\ref{lem:quadratic-character-sum}
yields
\(
\sum_{\mathbf{x}\in\F_2^N}
(-1)^{Q(\mathbf{x})+\varphi(\mathbf{x})}
\in\{0,\pm2^{N-h}\}.
\)
Consequently, every codeword with
a nonzero quadratic part has Hamming
weight at least
$d=2^{N-1}-2^{N-h-1}$.
This bound is attained by the evaluation
of $Q$, since
\[
\sum_{\mathbf{x}\in\F_2^N}(-1)^{Q(\mathbf{x})}
=2^{N-2h}
\left(\sum_{u,v\in\F_2}(-1)^{uv}\right)^h
=2^{N-h}.
\]
As every nonzero codeword of $L$ has
weight at least $2^{N-1}>d$, we obtain
$d_H(C_Q)=d$.

We now verify the hypotheses of
Theorem~\ref{thm:affine-subcode}.
Since $\dim C_Q=N+2$ and
$\dim L=N+1$, we have
$k=N+2$ and $A=k-\dim L=1$.
As $n=2^N$ and $n-2d=2^{N-h}$,
we take $\rho=N-h$, so that
$R=k-\rho-1=h+1$.
The condition
$1\leq h\leq\lfloor \frac{N}{2}\rfloor$
ensures that
$1\leq A\leq\rho\leq\dim L-1$.
To construct the required $R$-dimensional
subcode, let $U$ consist of the evaluations
of the functions
\(
\alpha Q+\sum_{i=1}^h\lambda_i v_i
\)
on $\F_2^N$ as $\alpha,\lambda_1,\ldots,\lambda_h$
range independently over $\F_2$.
Since $v_1,\ldots,v_h$ are independent
coordinate functions and $Q$ is not an
affine Boolean function, the evaluation
map defining $U$ is injective.
Hence $\dim U=h+1=R$.
By the definitions of $C_Q$, $L$, and $U$,
we have $U+L=C_Q$ and
\[
U\cap L=\left\{
\left(\sum_{i=1}^h\lambda_i v_i(\mathbf{x})\right)
_{\mathbf{x}\in\F_2^N}:
\lambda_1,\ldots,\lambda_h\in\F_2
\right\}.
\]
Thus every codeword in $U\setminus L$
is the evaluation of a function of the form
$Q+\sum_{i=1}^h\lambda_i v_i$.
Since
\(
Q+\sum_{i=1}^h\lambda_i v_i
=\sum_{i=1}^h(u_i+\lambda_i)v_i,
\)
the substitutions
$u_i\mapsto u_i+\lambda_i$,
$1\leq i\leq h$, induce a
permutation of the evaluation
positions. Consequently, the
corresponding codeword has the
same Hamming weight as the
evaluation of $Q$, which was
shown above to have weight $d$.
Thus every codeword in $U\setminus L$
has Hamming weight $d$.
On the other hand, every nonzero
codeword in $U\cap L$ is the
evaluation of a nonzero binary
linear function, which is balanced
and hence has Hamming weight $\frac{n}{2}$.

To verify the affine-subspace condition
of Theorem~\ref{thm:affine-subcode},
consider
\[
X=\{\mathbf{x}\in\F_2^N:
v_1(\mathbf{x})=\cdots=v_h(\mathbf{x})=0\}.
\]
The $h$ independent coordinate
constraints give $\dim X=N-h=\rho$.
Choose a generator matrix of $C_Q$
whose rows are the evaluations of
$1,u_1,v_1,\ldots,u_h,v_h,
z_1,\ldots,z_{N-2h},Q$.
On $X$, the functions
$v_1,\ldots,v_h$ and $Q$ are zero,
while $u_1,\ldots,u_h$ and
$z_1,\ldots,z_{N-2h}$ vary
independently. Consequently,
the columns indexed by $X$
form a $\rho$-dimensional
affine subspace.
Moreover, all generator-matrix
columns are pairwise distinct,
since the coordinate functions
separate distinct points of
$\F_2^N$. The constant row
also shows that $L$ contains
the all-one vector.

Thus all the hypotheses of
Theorem~\ref{thm:affine-subcode}
are satisfied. Applying~\eqref{eq:unified-ghw} with
$k=N+2$, $A=1$, and $R=h+1$,
we obtain, for $1\leq r\leq h+1$,
\(
d_r(C_Q)=2^N-2^{N-r}-2^{N-h-1}.
\)
For $h+2\leq r\leq N+1$,
the third range of
Theorem~\ref{thm:affine-subcode}
gives
$d_r(C_Q)=2^N-2^{N-r+1}$.
Since this expression agrees
with the preceding formula
at $r=h+1$, where both equal
$2^N-2^{N-h}$, it also holds
at this endpoint. Finally,
$d_{N+2}(C_Q)=2^N$,
completing the proof.
\end{proof}

\begin{remark}
For the admissible case $s=1$ of
Theorem~\ref{thm:relative-trace}, put $N=m-1$.
Under an affine identification of $D$ with
$\F_2^N$, the restriction of $f(x)=\Tr_1^m(x^3)$
to $D$ becomes a quadratic Boolean function $Q$.
By Lemma~\ref{lem:relative-normal-form},
the rank of the polar form $B_Q$ of $Q$ is
\[
\operatorname{rank}(B_Q)=
\begin{cases}
m-1,&\text{if }m\text{ is odd},\\
m-2,&\text{if }m\equiv2\pmod4,\\
m-4,&\text{if }m\equiv0\pmod4.
\end{cases}
\]
By Lemma~\ref{lem:trace-one-RM},
the punctured code $C(f)^{\overline D}$
is permutation-equivalent to the code $C_Q$
defined in Theorem~\ref{thm:single-quadratic}.
Thus, when $s=1$, the generalized Hamming
weight hierarchies given by
Theorems~\ref{thm:relative-trace}
and~\ref{thm:single-quadratic} coincide.
\end{remark}

\begin{example}\label{ex:quadratic-ranks}
Let $N=4$ and consider the quadratic
Boolean functions
\(
Q_1=x_1x_2,\quad
Q_2=x_1x_2+x_3x_4
\)
on $\F_2^4$. Their polar forms
have ranks $2$ and $4$, respectively.
For $i=1,2$, let $C_i=C_{Q_i}$ be the code
defined in Theorem~\ref{thm:single-quadratic}.
By Magma, the codes $C_1$ and $C_2$ have
parameters $[16,6,4]$ and $[16,6,6]$,
respectively.
By Theorem~\ref{thm:single-quadratic},
we obtain
\[
\begin{aligned}
\mathcal H(C_1)&=(4,8,12,14,15,16),\\
\mathcal H(C_2)&=(6,10,12,14,15,16).
\end{aligned}
\]
Thus, although $C_1$ and $C_2$ have the
same length and dimension, the different
ranks of the polar forms of $Q_1$ and $Q_2$
lead to different generalized Hamming
weight hierarchies.
\end{example}

\section{Punctured Codes from Cyclotomic Classes}
\label{sec:lines}

In this section, we investigate the
generalized Hamming weights of the
punctured codes with cyclotomic-class
position sets considered in~\cite{Wang2021}.
Let $q=2^s$ with $s\geq3$ odd, and
let $t$ be a positive divisor of
$q+1$, with $h=\frac{q+1}{t}$.
Fix a primitive element $\gamma$
of $\F_{q^2}$, and consider the
punctured code $C(f)^{\overline D}$
defined by
\(
D=\langle\gamma^t\rangle,\,
f(x)=x^{\frac{q^2-1}{3}}.
\)

When $3\nmid t$, we determine the first two
generalized Hamming weights of $C(f)^{\overline D}$,
while the complete weight hierarchy remains
to be determined. When $3\mid t$ and $h>1$,
we determine the complete generalized Hamming
weight hierarchy of $C(f)^{\overline D}$.

To establish these results, we first examine
the structure of the position set $D$.
Since
$\F_q^*=\langle\gamma^{q+1}\rangle
\subseteq D$ and
$|D|/|\F_q^*|=h$, the subgroup
$D$ is the disjoint union of
the $h$ cosets
$\gamma^{tj}\F_q^*$,
$0\leq j\leq h-1$.
Writing $L_j=\gamma^{tj}\F_q$,
which is a one-dimensional
$\F_q$-subspace of $\F_{q^2}$,
we obtain
\[
D=\bigcup_{j=0}^{h-1}
(L_j\setminus\{0\}).
\]
Consequently, the code has length
$n=|D|=h(q-1)$.

\begin{lemma}\label{lem:cyclic-line-values}
Put $\omega=\gamma^{\frac{q^2-1}{3}}\in\F_4^*$.
Then $f$ is constant on each $L_j\setminus\{0\}$.
If $3\nmid t$, then $f$ takes each of the three
values in $\F_4^*$ on exactly $\frac{h}{3}$
of the sets $L_j\setminus\{0\}$.
If $3\mid t$, then $f(x)=1$ for every $x\in D$.
\end{lemma}

\begin{proof}
Since $s$ is odd, we have
$3\mid(q+1)$, and hence
$q-1\mid\frac{q^2-1}{3}$.
For any $\lambda\in\F_q^*$,
we have $\lambda^{\frac{q^2-1}{3}}=1$.
Thus, for any $0\leq j\leq h-1$,
\(
f(\gamma^{tj}\lambda)
=(\gamma^{tj}\lambda)^{\frac{q^2-1}{3}}
=\omega^{tj},
\)
showing that $f$ is constant
on each $L_j\setminus\{0\}$.
If $3\nmid t$, then $3\mid h$
because $3\mid(q+1)=th$.
Since $\gcd(t,3)=1$, the residues
$tj$ modulo $3$ run through
$0,1,2$ as $j$ runs through
any three consecutive integers.
Consequently, as $j$ ranges
from $0$ to $h-1$, each element
of $\F_4^*$ occurs among the
values $\omega^{tj}$ exactly
$\frac{h}{3}$ times.
If $3\mid t$, then $\omega^{tj}=1$
for all $0\leq j\leq h-1$,
since $\omega$ has order three.
Hence $f(x)=1$ for every $x\in D$.
\end{proof}

\begin{lemma}\label{lem:cyclotomic-character-sum}
For $b\in\F_{q^2}^*$, let
$M_b=\{x\in\F_{q^2}:
\Tr_s^{2s}(bx)=0\}$,
which is a one-dimensional
$\F_q$-subspace of $\F_{q^2}$.
Then, for every $a\in\F_{q^2}$,
we have
\[
S_D(a,b)+
\sum_{j=0}^{h-1}
(-1)^{\Tr_1^{2s}(a\omega^{tj})}
=
\begin{cases}
q(-1)^{\Tr_1^{2s}(a\omega^{tj_0})},
&\text{if }M_b=L_{j_0},\\[2mm]
0,
&\text{if }M_b\notin\{L_0,\ldots,L_{h-1}\}.
\end{cases}
\]
For $b=0$, we have
\(
S_D(a,0)=(q-1)
\sum_{j=0}^{h-1}
(-1)^{\Tr_1^{2s}(a\omega^{tj})}.
\)
\end{lemma}

\begin{proof}
For $b\ne0$, by the nondegeneracy of the
relative trace pairing, the map
$x\mapsto\Tr_s^{2s}(bx)$ is a nonzero
$\F_q$-linear map from $\F_{q^2}$ to $\F_q$.
Hence $M_b$ is a one-dimensional
$\F_q$-subspace of $\F_{q^2}$.
For $x=\gamma^{tj}\lambda\in L_j$,
where $\lambda\in\F_q$, the transitivity
of the trace gives
\(
\Tr_1^{2s}(bx)
=\Tr_1^s(\lambda\Tr_s^{2s}(b\gamma^{tj})).
\)
Since $\Tr_s^{2s}(b\gamma^{tj})=0$
if and only if $L_j=M_b$,
the restriction of
$x\mapsto\Tr_1^{2s}(bx)$ to $L_j$
is either the zero map or a nonzero
$\F_2$-linear map.
By the orthogonality relation
of additive characters, we obtain
\[
\sum_{x\in L_j\setminus\{0\}}
(-1)^{\Tr_1^{2s}(bx)}
=
\begin{cases}
q-1,&\text{if }L_j=M_b,\\
-1,&\text{if }L_j\ne M_b.
\end{cases}
\]
By Lemma~\ref{lem:cyclic-line-values},
$f(x)=\omega^{tj}$ for every
$x\in L_j\setminus\{0\}$.
Using the disjoint decomposition
of $D$, we obtain
\(
S_D(a,b)=
\sum_{j=0}^{h-1}
(-1)^{\Tr_1^{2s}(a\omega^{tj})}
\sum_{x\in L_j\setminus\{0\}}
(-1)^{\Tr_1^{2s}(bx)}.
\)
Substituting the preceding character-sum
evaluation into this expression yields
the claimed identity for $b\ne0$.
When $b=0$, each inner sum equals
$q-1$, giving the remaining formula.
\end{proof}

We first consider the case $3\nmid t$,
in which $f$ takes three distinct values on $D$.
The following proposition determines the first
two generalized Hamming weights of
$C(f)^{\overline D}$.

\begin{proposition}\label{prop:cyclic-first-two}
Suppose that $3\nmid t$.
Then $C(f)^{\overline D}$ is a binary
linear code with parameters
$[n,2s+2,2^{s-1}(h-1)-\frac{2h}{3}]$,
and its second generalized Hamming
weight is
\[
d_2(C(f)^{\overline D})
=\frac{3}{2}d_1(C(f)^{\overline D}).
\]
\end{proposition}

\begin{proof}
By Lemma~\ref{lem:cyclic-line-values},
the function $f$ takes each value
in $\F_4^*$ on exactly $\frac{h}{3}$
of the sets $L_j\setminus\{0\}$.
Consequently, trace transitivity
and the $\F_4$-linearity of
$\Tr_2^{2s}$ give
\(
\Tr_1^{2s}(af(x))
=\Tr_1^2\bigl(f(x)\Tr_2^{2s}(a)\bigr).
\)
Since $s$ is odd, $\Tr_2^{2s}$
restricts to the identity on $\F_4$.
Thus, for any $a\in\F_{q^2}$,
the choice $a'=\Tr_2^{2s}(a)\in\F_4$
gives
$\Tr_1^{2s}(af(x))
=\Tr_1^{2s}(a'f(x))$
for every $x\in D$.
Hence every codeword of
$C(f)^{\overline D}$ can be written as
$(\Tr_1^{2s}(af(x)+bx))_{x\in D}$,
where $a\in\F_4$ and $b\in\F_{q^2}$.

Since $\omega$ has order three,
we have $\F_4^*=\{1,\omega,\omega^2\}$
and $\omega^2+\omega+1=0$.
For $a\in\F_4^*$, since $s$ is odd,
the map $y\mapsto\Tr_1^{2s}(ay)$ on $\F_4$
coincides with the nonzero $\F_2$-linear map
$y\mapsto\Tr_1^2(ay)$.
Since $\Tr_1^2(1)=0$, its kernel is
$\{0,a^{-1}\}$.
Consequently, $\Tr_1^{2s}(ay)=0$ if $y=a^{-1}$,
and $\Tr_1^{2s}(ay)=1$ for the other two
elements of $\F_4^*$.
Since $f(x)=\omega^{tj}$ on
$L_j\setminus\{0\}$, the value
distribution given above yields
\[
\sum_{j=0}^{h-1}(-1)^{\Tr_1^{2s}(a\omega^{tj})}
=\frac{h}{3}\sum_{y\in\F_4^*}(-1)^{\Tr_1^{2s}(ay)}
=\frac{h}{3}(1-1-1)=-\frac{h}{3}.
\]
By Lemma~\ref{lem:cyclotomic-character-sum}, the
character sums $S_D(a,b)$ for $a\ne0$ and
$b\ne0$ belong to
$\{q+\frac h3,-q+\frac h3,\frac h3\}$,
while $S_D(a,0)=-\frac{n}{3}$ for $a\ne0$.
For $a=0$ and $b\ne0$, the possible sums
are $q-h$ and $-h$.
Since $h\ge3$ and $q\ge8$,
all these character sums have
absolute value less than $n=h(q-1)$.
Thus no nonzero parameter pair
$(a,b)\in\F_4\times\F_{q^2}$
produces the zero codeword.
Consequently, the evaluation map
is injective, and hence
$\dim C(f)^{\overline D}=2s+2$.
The largest possible character sum for a
nonzero codeword is $q+\frac{h}{3}$.
Taking $a=b=1$, we have
$M_b=L_0=\F_q$ and
$\Tr_1^{2s}(a\omega^{t\cdot0})
=\Tr_1^{2s}(1)=0$.
By Lemma~\ref{lem:cyclotomic-character-sum},
$S_D(1,1)=q+\frac{h}{3}$.
Therefore
\[
d_1(C(f)^{\overline D})
=\frac{n-q-\frac h3}{2}
=2^{s-1}(h-1)-\frac{2h}{3}.
\]

To determine the second generalized
Hamming weight, we construct a
two-dimensional subcode whose three
nonzero codewords all have minimum weight.
For $i=0,1,2$, put $a_i=\omega^{-ti}$.
Since $3\nmid t$, we have
$\{a_0,a_1,a_2\}=\F_4^*$, and hence
\(
a_0+a_1+a_2=1+\omega+\omega^2=0.
\)
Moreover, for each $i=0,1,2$, we have
\(
\Tr_1^{2s}(a_i\omega^{ti})
=\Tr_1^{2s}(1)=0.
\)
For $i=0,1,2$, define
\[
N_i=\{b\in\F_{q^2}:
\Tr_s^{2s}(bx)=0
\text{ for all }x\in L_i\}.
\]
Since $L_i=\gamma^{ti}\F_q$
and $\ker(\Tr_s^{2s})=\F_q$,
we have $N_i=\gamma^{-ti}\F_q$.
Thus the $N_i$ are one-dimensional
$\F_q$-subspaces satisfying
$N_i\cap N_j=\{0\}$ whenever
$i\ne j$.
Since $\F_{q^2}=N_0\oplus N_1$,
choose $0\ne b_2\in N_2$ and write
$b_2=b_0+b_1$, where $b_i\in N_i$
for $i=0,1$. Since $b_2\ne0$ and
$N_2\cap N_i=\{0\}$ for $i=0,1$,
both $b_0$ and $b_1$ are nonzero.
As $b_i\in N_i\setminus\{0\}$,
we have $M_{b_i}=b_i^{-1}\F_q=L_i$
for $i=0,1,2$. For $i=0,1,2$, let
$c_i=(\Tr_1^{2s}(a_if(x)+b_ix))_{x\in D}$.
By the preceding construction and
Lemma~\ref{lem:cyclotomic-character-sum},
we have $S_D(a_i,b_i)=q+\frac{h}{3}$,
and hence
$\operatorname{wt}_H(c_i)
=d_1(C(f)^{\overline D})$.
Moreover, $a_0+a_1+a_2=0$
and $b_0+b_1+b_2=0$ imply
$c_0+c_1+c_2=0$.
Since $c_0+c_1=c_2\ne\mathbf{0}$,
we have $c_0\ne c_1$.
As $c_0$ and $c_1$ are nonzero binary
codewords, they are linearly independent.
Thus $V=\operatorname{span}_{\F_2}\{c_0,c_1\}$
is a two-dimensional subcode of
$C(f)^{\overline D}$ with
$V\setminus\{\mathbf{0}\}=\{c_0,c_1,c_2\}$.
Since every two-dimensional binary subcode
$U$ of $C(f)^{\overline D}$ has exactly
three nonzero codewords, each of weight
at least $d_1(C(f)^{\overline D})$,
Lemma~\ref{lem:support-average} gives
\(
|\operatorname{Supp}(U)|
=\frac12\sum_{c\in U}\operatorname{wt}_H(c)
\ge\frac32d_1(C(f)^{\overline D}).
\)
Since the three nonzero codewords of
the subcode $V$ constructed above
all have minimum weight, this lower
bound is attained by $V$.
Therefore, by the definition of the
second generalized Hamming weight,
\[
d_2(C(f)^{\overline D})
=\min_{\substack{U\subseteq C(f)^{\overline D}\\
\dim U=2}}|\operatorname{Supp}(U)|
=\frac32d_1(C(f)^{\overline D}).
\]
\end{proof}

We next consider the case $3\mid t$ and $h>1$.
In this case, $f$ is constant on $D$, which
allows us to determine the complete generalized
Hamming weight hierarchy of $C(f)^{\overline D}$.

\begin{theorem}\label{thm:cyclic-lines}
Suppose that $3\mid t$ and $h>1$.
Then $C(f)^{\overline D}$ is a binary
linear code with parameters
$[n,2s+1,2^{s-1}(h-1)]$, and its
complete generalized Hamming weight
hierarchy is given by
\[
d_r(C(f)^{\overline D})=
\begin{cases}
(2^s-2^{s-r})(h-1),
&\text{if }1\leq r\leq s,\\
n-2^{2s-r},
&\text{if }s<r\leq 2s,\\
n,
&\text{if }r=2s+1.
\end{cases}
\]
\end{theorem}

\begin{proof}
By Lemma~\ref{lem:cyclic-line-values},
$f=1$ throughout $D$ under the
present assumption, so every codeword
of $C(f)^{\overline D}$ has the form
$(\Tr_1^{2s}(a+bx))_{x\in D}$,
where $a,b\in\F_{q^2}$.
In particular,
$S_D(a,b)=(-1)^{\Tr_1^{2s}(a)}S_D(0,b)$.
For $b\ne0$, setting $a=0$ in
Lemma~\ref{lem:cyclotomic-character-sum}
gives
\[
S_D(0,b)=
\begin{cases}
q-h,&\text{if }M_b\in\{L_0,\ldots,L_{h-1}\},\\
-h,&\text{otherwise}.
\end{cases}
\]
Since $3\mid t$, we have
$h\le\frac{q+1}{3}$ and hence
$q-h>h$. Moreover, $h>1$
ensures that both $q-h$ and $h$
are strictly smaller than
$n=h(q-1)$. Consequently,
$|S_D(a,b)|<n$ whenever $b\ne0$,
so no such parameter pair
$(a,b)$ produces the zero codeword.
When $b=0$, the corresponding
codeword is zero precisely when
$\Tr_1^{2s}(a)=0$.
Thus the evaluation map has a
kernel of dimension $2s-1$,
and hence
$\dim C(f)^{\overline D}=2s+1$.
The same character-sum values
also determine the minimum distance.
For $b\ne0$, the largest possible
value of $S_D(a,b)$ is $q-h$,
attained by taking $a=0$ and
choosing $b$ such that $M_b=L_j$
for some $j$. Since codewords
with $b=0$ are either zero or
the all-one vector, we obtain
\(
d_1(C(f)^{\overline D})
=\frac{n-(q-h)}{2}
=2^{s-1}(h-1).
\)

For $1\le r\le s$, the generalized Griesmer
bound gives
\[
d_r(C(f)^{\overline D})
\ge\sum_{i=0}^{r-1}
\left\lceil\frac{d_1(C(f)^{\overline D})}{2^i}
\right\rceil
=(2^s-2^{s-r})(h-1),
\]
where the equality follows since
$d_1(C(f)^{\overline D})=2^{s-1}(h-1)$
and $r\le s$, so every term
inside the ceiling is an integer.
To attain this bound, fix $L_j$ and
consider the subcode
\[
U_j=\left\{
(\Tr_1^{2s}(bx))_{x\in D}:
\Tr_s^{2s}(bx)=0
\text{ for all }x\in L_j
\right\}.
\]
Since $L_j=\gamma^{tj}\F_q$,
the condition defining $U_j$
is equivalent to
$b\in\gamma^{-tj}\F_q$.
Thus the admissible parameters
form a one-dimensional
$\F_q$-subspace. As no nonzero $b$ produces the zero
codeword, we have $\dim U_j=s$.
Moreover, every nonzero
admissible $b$ satisfies
$M_b=L_j$, so
Lemma~\ref{lem:cyclotomic-character-sum}
shows that every nonzero codeword
of $U_j$ has Hamming weight
$d_1(C(f)^{\overline D})$.
Consequently, for each $1\le r\le s$,
let $V$ be an $r$-dimensional subcode
of $U_j$. Since all $2^r-1$ nonzero
codewords of $V$ have Hamming weight
$d_1(C(f)^{\overline D})$,
Lemma~\ref{lem:support-average} gives
\(
|\operatorname{Supp}(V)|
=\frac{2^r-1}{2^{r-1}}
d_1(C(f)^{\overline D})
=(2^s-2^{s-r})(h-1).
\)
Combining
$d_r(C(f)^{\overline D})\le|\operatorname{Supp}(V)|$
with the preceding generalized Griesmer
lower bound, we obtain
$d_r(C(f)^{\overline D})
=(2^s-2^{s-r})(h-1)$
for $1\le r\le s$.

For the remaining weights, choose an
$(s-1)$-dimensional binary subspace
$W$ of $L_j$ and an element
$x_0\in L_j\setminus W$.
Then $x_0+W\subseteq
L_j\setminus\{0\}\subseteq D$.
Let $\beta_1,\ldots,\beta_{2s}$ be an
$\F_2$-basis of $\F_{q^2}$.
Since $f(x)=1$ for every $x\in D$,
a generator matrix of $C(f)^{\overline D}$
can be chosen with the following columns
indexed by $x\in D$:
\[
\mathbf{g}(x)=
(1,\Tr_1^{2s}(\beta_1x),\ldots,
\Tr_1^{2s}(\beta_{2s}x))^T.
\]
By the linearity of the trace and
the nondegeneracy of the trace pairing,
the generator columns are pairwise
distinct, and those indexed by
$x_0+W$ form an $(s-1)$-dimensional
binary affine subspace. Since the first row of the
generator matrix is the all-one
vector, Proposition~\ref{prop:affine-tail}
applies with $\rho=s-1$ and
code dimension $2s+1$, yielding
$d_r(C(f)^{\overline D})=n-2^{2s-r}$
for $s<r\le2s$.
Finally,
$d_{2s+1}(C(f)^{\overline D})=n$.
\end{proof}

\begin{remark}
When $h=1$, we have $t=q+1$, $D=\F_q^*$,
and $f(x)=1$ for every $x\in D$.
In this case, $C(f)^{\overline D}$ is
permutation-equivalent to the code obtained
from $\RM(1,s)$ by deleting the coordinate
indexed by the zero vector.
Its parameters are $[2^s-1,s+1,2^{s-1}-1]$.
Since its generator columns are pairwise
distinct and the column set contains an
$(s-1)$-dimensional affine subspace,
Proposition~\ref{prop:affine-tail} gives
\[
d_r(C(f)^{\overline D})=
\begin{cases}
2^s-1-2^{s-r},
&\text{if }1\leq r\leq s,\\
2^s-1,
&\text{if }r=s+1.
\end{cases}
\]
\end{remark}

\section{Conclusion}
\label{sec:conclusion}

In this paper, we have investigated the generalized
Hamming weight hierarchies of several families of
punctured binary linear codes arising from finite-field
functions. We established a sufficient affine-subcode
criterion for determining complete weight hierarchies
and applied it to an auxiliary family of binary
defining-set codes. By establishing permutation
equivalences with suitable members of this family,
we determined the complete weight hierarchies of
two families of punctured codes with trace-one
position sets. Using quadratic-form techniques and
the affine-subcode criterion, we further obtained
complete weight hierarchies for punctured codes
associated with relative-trace functions and
quadratic extensions of first-order Reed--Muller
codes. For codes with cyclotomic-class position sets,
we determined the first two generalized Hamming
weights when $3\nmid t$, and the complete weight
hierarchy when $3\mid t$ and $h>1$.

The determination of the complete weight hierarchy
in the case $3\nmid t$ remains a problem for further
investigation. The results of this paper demonstrate
how the algebraic structure of finite-field functions
and the affine structure of generator-matrix columns
can be used to determine the generalized Hamming
weights of binary linear codes.

\end{document}